%% file: manuscript_e_v2.6.tex
\documentclass[review, 12pt]{elsarticle}
\usepackage{lineno, hyperref}
\usepackage{caption}
\usepackage[subrefformat=parens]{subcaption}
\usepackage{color}
\renewcommand{\textcolor}[2]{#2}
\usepackage{array}
\usepackage{arydshln}
\usepackage{threeparttable}
\modulolinenumbers[1]
\journal{Radiation Measurements}
\begin{document}

\begin{frontmatter}
\title{A method for energy calibration of scintillation detectors using 511 keV photons produced in cosmic-ray-induced air showers}
%
%
%%%%%%%%%%%%%%%%%%%%%%%%%%%%%%%%%%%%%
%Uncertainty of gamma-ray detection sensitivit in astronomical observations using underground water Cherenkov muon detector array with extensive air shower array

\author[a]{M. Aoyagi}
\author[b]{M. Ohnishi}
\author[c]{K. Hibino}
\author[d]{N. Hotta}
\author[e]{D. Ikeda}
\author[f]{Y. Katayose\corref{mycorrespondingauthor}}
\cortext[mycorrespondingauthor]{Corresponding author}
\ead{katayose-yusaku-dv@ynu.ac.jp}
\author[b]{K. Kawata}
\author[f]{Y. Noguchi}
\author[g]{A. Shiomi}
\author[h]{Y. Tameda}
\author[c]{S. Udo}
\author[i]{K. Yamazaki}
\author[b]{M. Takita}
\address[a]{College of Engineering Science, Yokohama National University, Yokohama 240-8501, Japan}
\address[b]{Institute for Cosmic Ray Research, University of Tokyo, Kashiwa, Chiba 277-8582, Japan}
\address[c]{Faculty of Engineering, Kanagawa University, Yokohama 221-8686, Japan}
\address[d]{Faculty of Education, Utsunomiya University, Utsunomiya 321-8505, Japan}
\address[e]{Faculty of Engineering, Yokohama National University, Yokohama 240-8501, Japan}
\address[f]{Graduate School of Engineering Science, Yokohama National University, Yokohama 240-8501, Japan}
\address[g]{College of Industrial Technology, Nihon University, Narashino 275-8575, Japan}
\address[h]{Graduate School of Engineering, Osaka Electro-Communication University,
 Hatsu-cho, Neyagawa-shi, Osaka 572-8530, Japan}
\address[i]{College of Engineering, Chubu University, Kasugai, Aichi 487-8501, Japan}
%
%
%%%%%%%%%%%%%% Abstract %%%%%%%%%%%%%%%%%%%%%%%%%%%%%%%%%%%%
\begin{abstract}
The main components of electromagnetic air showers reaching the Earth's surface are gamma rays, electrons, and positrons, including 511\,keV gamma rays from positron annihilation.
In this study, we demonstrated through both Monte Carlo simulations and experimental measurements that these spontaneously emitted 511\,keV gamma rays can be efficiently detected using a coincidence trigger associated with air showers and can also be used to calibrate the energy of crystal scintillation detectors. 
\textcolor{red}{
The Monte Carlo simulations showed that the ratio of the 511\,keV annihilation peak to the underlying gamma-ray continuum, evaluated in 10\,keV bins for an ideal detector without energy resolution, was approximately 0.87. 
This ratio remained nearly constant from sea level to approximately 4500\,m above sea level, varying only from $0.86\pm0.02$ to $0.89\pm0.01$.
}
\textcolor{red}{Coincidence measurements between a 7.6\,cm $\times$ 7.6\,cm NaI(Tl) scintillation detector and a five-detector plastic scintillator air-shower array (events with at least four detectors hit) at sea level over 49\,days yielded a 511\,keV peak with a signal-to-noise ratio of \textcolor{blue}{$14.3\pm0.7$}.
}
At the Norikura Observatory (2770\,m above sea level), coincidence measurements between the  NaI(Tl) detectors surrounded by lead blocks and a small plastic scintillation detector yielded a signal-to-noise ratio of \textcolor{blue}{$13.4  \pm 1.1$} after only approximately 1\,h of observation.
These results demonstrate that naturally occurring 511\,keV gamma rays in extensive air showers can serve as a practical reference for the energy calibration.

\end{abstract}
%%%%%%%%%%%%%%%%%%%%%%%%%%%%%%%%%%%%%%%%%%%%%%%%%%%%%%%%%%%%%%%%%%%%%%%%%%%%%%%%%%%%%%%


\end{frontmatter}

%\linenumbers

%%%%%%%% Introduction %%%%%%%%%%%%%%%%%%%%%%%%%%%%%%%%%%%%%%%%%%%%%%%%%%%%%%%%%%%%%%%%%%%%%%%%%%
\section{Introduction}
\label{sec:intro}
\par
\textcolor{red}{
Crystal scintillators are widely used to measure the energy of gamma rays in medical imaging~\cite{PET_2022,PET_LSO2008,PET_LYSO2008,PET_BGO2011,SPECT_NaI2012}, environmental radiation monitoring, space-based cosmic-ray observations~\cite{CALET_Apj2018,TASC_ICRC2003,Fermi_Apj2009,DAMPE_NIMA2016}, and accelerator experiments~\cite{CMS_JINST2013,Belle_NIMA2002}.
Their energy calibration is generally performed with radioactive sources emitting gamma rays of known energies, such as $^{60}$Co, $^{137}$Cs, and $^{22}$Na~\cite{Knoll,NIMA_2020,NIMA_2000,22Na_SENSORS}, or with natural radioactive isotopes such as $^{40}$K~\cite{IAEA}.
An extensive air shower is a cascade of secondary particles initiated when a high-energy primary particle, such as a cosmic ray or gamma ray, interacts with an atomic nucleus in the Earth’s atmosphere~\cite{Gaisser}. Its secondary particles, mainly cosmic-ray muons, which lose energy by ionization at a nearly constant rate, are also used for calibration~\cite{PDG,Muon_NIMA1997}.
}
\par
\textcolor{red}{
In this study, we investigate a method for measuring 511\,keV gamma rays from positron annihilation in extensive air showers. Monte Carlo simulations (MCSs) of extensive air showers predict an excess of such gamma rays~\cite{EXPACS}. At high altitudes, where the intensity of secondary particles is significantly enhanced, balloon-borne observations have shown that the detection rate of 511\,keV gamma rays increases with altitude~\cite{Balloon511KeV_1}, and enhancements associated with thundercloud activity have also been reported~\cite{Balloon511KeV_2,Balloon511KeV_3}. At lower altitudes, however, the fluxes of secondary electrons and positrons are reduced by atmospheric attenuation, and the signal is buried in the background radiation. The use of these gamma rays for detector energy calibration has therefore rarely been investigated.
}
\par
%We focus on 511\,keV gamma rays from positron annihilation in extensive air showers.
We demonstrate that 511\,keV gamma rays produced in extensive air showers can be detected with a compact NaI(Tl) scintillation detector by synchronizing the data acquisition with an appropriate air-shower trigger signal.
We further show that these gamma rays can be used for the energy calibration of scintillation detectors. In Section~\ref{sec:MC_AS_gamma}, the intensity and lateral distribution of gamma rays in extensive air showers are evaluated by MCSs for six observation altitudes ranging from 24\,m to 4500\,m above sea level. In Section~\ref{sec:Exp_NU}, we present the results of observations conducted at an altitude of 24\,m, whereas in Section~\ref{sec:Exp_Norikura}, we describe measurements carried out at an altitude of 2770\,m. For both experiments, the signal-to-noise (S/N) ratio of the 511\,keV gamma-ray peak is evaluated, demonstrating the feasibility of using these gamma rays for the energy calibration of crystal scintillation detectors.
\section{Characteristics of secondary gamma rays in cosmic-ray-induced air showers}
\label{sec:MC_AS_gamma}
\textcolor{red}{
Primary cosmic rays, which are mostly protons, enter the atmosphere and produce extensive air showers through hadronic interactions with atmospheric nuclei~\cite{Gaisser}. Neutral pions decay into gamma rays, which initiate electromagnetic cascades through pair production and bremsstrahlung. The electrons and positrons in the cascade reach their maximum number at the shower maximum, and the shower particles reach the ground over lateral distances of several hundred meters to several kilometers. Positrons that come to rest in the atmosphere or in surrounding materials annihilate with electrons, emitting two 511\,keV gamma rays. Extensive air showers are therefore expected to contain many 511\,keV gamma rays, whose intensity depends on the observation altitude.
}
\par
In this study, we first investigated the intensity and characteristics of these gamma rays via MCSs of cosmic-ray-induced extensive air showers.
%
%%%%%%%%%%%%%%%%%%%%%%%%%%%%%%%%%%%%%%%%%%%%%%%%%%%%%%%%%%%%%%%%%%%%%%%%%%%%%%%%
%
%
\subsection{Simulation settings}
\label{subsec:MCsetting}

Cosmic-ray-induced extensive air showers were simulated using the CORSIKA code (version 7.6400)~\cite{CORSIKA}.
The simulation parameters are summarized in Table~\ref{tb:SIM_setting_train1}.
In this section, air showers were generated under two different primary cosmic-ray conditions. The first assumed a realistic cosmic-ray composition (Primary Condition I), whereas the second used monoenergetic primary particles (Primary Condition II).
Although the composition of cosmic-ray nuclei above several hundred \textcolor{red}{TeV} has not yet been firmly established, the primary energy spectra and elemental abundances adopted in this study follow the composition model proposed by Shibata et al.~\cite{APJ_Shibata}, which successfully reproduces the results of direct observations up to several \textcolor{red}{TeV}. 
We generated air showers initiated by primary cosmic rays with the composition shown in Fig.~\ref{fig:CR_spectrum} over the energy range from 100\,GeV to 10\,PeV, with a zenith angle less than $60^{\circ}$.
For hadronic interactions, SIBYLL~2.3c~\cite{Ahn2009SIBYLL21,SIBYLL23} and FLUKA (version 2011.2x)~\cite{Fluka} were used as the high- and low-energy interaction models, respectively. Electromagnetic interactions were simulated using the EGS4 package~\cite{EGS4}, which is implemented in CORSIKA~\cite{CORSIKA}. Electrons, positrons, and gamma rays were tracked to a kinetic energy as low as 100\,keV, whereas hadrons and muons were tracked to 300\,MeV. The characteristics of secondary gamma rays, electrons, and positrons were investigated at six observation altitudes ranging from 24\,m to 4500\,m above sea level.
\begin{table}[ht]
\caption{Simulation parameters used in the CORSIKA calculations.}
\label{tb:SIM_setting_train1}
\begin{tabular}{ll}
\hline\noalign{\smallskip}
Primary Condition I &  \\
Primary spectrum and composition & Shibata model~\cite{APJ_Shibata} \\
Primary energy & 100\,GeV--10\,PeV \\
Zenith angle & $\leq 60^{\circ}$ \\
\hdashline
Primary Condition II & \\
Primary  & Proton\\
Primary energy & 1\,TeV, 10\,TeV, 100\,TeV \\
Zenith angle   & $0^{\circ}$ \\
\hline
High-energy hadronic model & SIBYLL 2.3c \\
Low-energy hadronic model & FLUKA (2011.2x) \\
Electromagnetic model & EGS4 \\
Tracking thresholds &
$\gamma$, $e^{\pm}$: 100~keV,  Hadrons: 300~MeV \\
& Muons: 300~MeV \\
Observation altitudes &
24\,m (Nihon University Observatory) \\
& 500\,m , 1,500\,m \\
& 2,770\,m (Norikura Observatory) \\
& 3,500\,m , 4,500\,m \\
\noalign{\smallskip}\hline
\end{tabular}
\end{table}
\subsection{Energy spectrum of secondary gamma rays in cosmic-ray-induced air showers}
\label{subsec:MC_CORSIKA_E}
Gamma rays, electrons, and positrons in an air shower reach the ground while repeatedly generating one another through electromagnetic cascade processes.
First, we investigated the characteristics of shower particles at an altitude of  2770\,m. 
Fig.~\ref{fig:Espectrum_Norikura} shows the energy spectra of electrons, positrons, and gamma rays per air shower generated under Primary Condition I.
%at an observation altitude of 2770\,m.
%
The gamma-ray intensity exceeds the electron intensity over the entire energy range.
The gamma-ray-to-electron intensity ratio is approximately 12.2 at 10\,MeV and increases to approximately 31.0 at 1\,MeV as the particle energy decreases.
Although these electrons also contribute as background noise in gamma-ray measurements with scintillators, their intensity is relatively low.
By contrast, the electron-to-positron intensity ratio is approximately 2.0 at 10\,MeV, corresponding to a charge-excess fraction of
\[
\frac{N_{e^-}-N_{e^+}}
     {N_{e^-}+N_{e^+}}
\simeq 33\%.
\]
Although this value is somewhat larger than the typical charge-excess fraction of 10--20\% reported in the literature~\cite{Askaryan1962}, the discrepancy is attributable to the increasing contributions of Compton scattering, $\delta$-ray production, and positron annihilation in the low-energy region~\cite{Lafebrea}. The electron-to-positron ratio further increases with decreasing energy, reaching approximately 12.3 at 1\,MeV.
%
%A total of $5\times10^{5}$ primary cosmic-ray events for each altitude were simulated to investigate the energy spectra of secondary particles in extensive air showers. 
%%%%%%%%%%%%%%%
%
%
%
\par A prominent excess is clearly observed at 511\,keV in the gamma-ray spectrum; this excess is attributed to positron annihilation occurring within the air shower.
To quantify the strength of the 511\,keV annihilation peak, we estimated the pedestal intensity at 511\,keV, $N_{\rm ped}(511~{\rm keV})$, by interpolating the underlying continuum excluding the excess component. The excess intensity is then defined as
\[
N_{\rm excess}(511~{\rm keV})
=
N(511~{\rm keV})
-
N_{\rm ped}(511~{\rm keV}),
\]
where $N(511~{\rm keV})$ is the observed gamma-ray intensity at 511\,keV.
The relative strength of the annihilation peak was evaluated using the signal-to-pedestal ratio, $R_{\rm SP}$,
as defined by the following equation:
\begin{equation}
R_{\rm SP}
=
\frac{N_{\rm excess}(511~{\rm keV})}
     {N_{\rm ped}(511~{\rm keV})}.
\end{equation}
Fig.~\ref{fig:SPRatio_A} presents the gamma-ray spectra in the energy range from 400\,keV to 600\,keV for six observation altitudes between sea level and 4500\,m above sea level.
The pedestal intensity at 511\,keV is $3.0\times10^{-2}$ per 10\,keV at an altitude of 24\,m and increases to $3.6\times10^{-1}$ per 10\,keV at 4500\,m, corresponding to an increase by a factor of approximately 12. Likewise, the excess intensity increases from $2.6\times10^{-2}$ to $3.1\times10^{-1}$ per 10\,keV, which is also an approximately 12-fold increase.
The resultant values of $R_{\rm SP}$ are shown in Fig.~\ref{fig:SPRatio_B}. The solid line indicates the average value of approximately 0.87. The minimum and maximum values are $0.86\pm0.02$ and $0.89\pm0.01$, respectively, indicating that the relative strength of the 511\,keV annihilation peak is nearly independent of the observation altitude.
%
%%%%%%%%%%%%%%%%%
%
\subsection{Lateral distribution of 511\,keV gamma rays}
We next investigated the lateral distribution of the 511\,keV gamma rays for air showers observed at the altitude of the Norikura Observatory (2770\,m above sea level).
Fig.~\ref{fig:GammaLateral_Norikura} 
shows the lateral distribution of 511 keV gamma rays in air showers generated under Primary Condition I.
The vertical axis indicates the cumulative fraction of events within a given distance from the shower core.
The result is shown by the solid curve in Fig.~\ref{fig:GammaLateral_Norikura}. Approximately 33\% of the 511\,keV gamma rays are contained within a radius of 100\,m, whereas approximately 85\% are contained within 1000\,m of the shower core.
In practical observational experiments, scintillators are typically housed in metal enclosures, and lead blocks are often placed around the detectors to shield them from environmental radiation.
Gamma rays with energies greater than 1.022\,MeV can produce electron--positron pairs in matter. Positrons that have slowed subsequently interact with the surrounding material and generate 511\,keV gamma rays through annihilation. Electrons can also produce gamma rays via bremsstrahlung, which may ultimately lead to the production of 511\,keV gamma rays. However, positrons generate 511\,keV gamma rays more directly.
To obtain a qualitative understanding of the properties of the abundant few-\textcolor{red}{MeV} electromagnetic component particles present in air showers, we counted gamma rays, positrons, and electrons in the energy range from approximately 1.022\,MeV to 5\,MeV. Their lateral distributions are shown in Fig.~\ref{fig:GammaLateral_Norikura} by the short-dashed, dotted, and long-dashed curves, respectively.
The lateral distribution of gamma rays in the few-\textcolor{red}{MeV} energy range is similar to that of the 511\,keV gamma rays. Likewise, the lateral distributions of positrons and electrons do not differ significantly from that of the 511\,keV gamma rays. In all cases, approximately 85\% of the particles are contained within 1000\,m of the shower core.
\par Fig.~\ref{fig:Lateral_Rsp_Norikura}(a) shows the variation of the $R_{\mathrm{SP}}$ value for vertically incident proton-induced air showers generated under Primary Condition II.
The filled black circles, filled black squares, open circles, and open squares represent the results for 100\,GeV, 1\,TeV, 10\,TeV, and 100\,TeV primary protons, respectively.
For all of the primary energies, $R_{\mathrm{SP}}$ is largest at a distance of approximately 100\,m from the shower core, with values ranging from approximately 0.9 to 1.0.
For 100\,GeV proton showers, $R_{\mathrm{SP}}$ is approximately $0.68 \pm 0.01$ at a distance of approximately 700\,m.
The average value within 1000\,m from the shower core is $0.86 \pm 0.04$.
The results obtained for showers generated under Primary Condition I in Table~\ref{tb:SIM_setting_train1}, using the cosmic-ray composition shown in Fig.~\ref{fig:CR_spectrum}, are presented in Fig.~\ref{fig:Lateral_Rsp_Norikura}(b). The solid line indicates the average value over all events and is approximately $0.88 \pm 0.01$.
The leftmost data point, corresponding to the region closest to the shower core, is somewhat smaller, with $R_{\mathrm{SP}} = 0.70 \pm 0.03$. However, all other points remain close to 0.9 and are nearly constant out to a distance of 1000\,m. Because this calculation includes showers with zenith angles as large as 60$^\circ$, the contribution of inclined showers is likely responsible for the absence of a substantial decrease in $R_{\mathrm{SP}}$ at large distances from the shower core.
\par These results suggest that the majority of electromagnetic particles are distributed within 1\,km of the shower core and that comparable values of $R_{\mathrm{SP}}$ can be obtained irrespective of which part of the shower is sampled.
%
%
%%% NU %%%%%%%%%%%%%%%%%%%%%%%%%%%%%%%%%%%%%%%%%%%%%%%%%%%%%%%%%
%
\section{Measurement of 511\,keV gamma rays coincident with trigger signals from a small air-shower array at sea level}
\label{sec:Exp_NU}
As shown in Section~\ref{sec:MC_AS_gamma}, the 511\,keV gamma rays produced by positron annihilation in cosmic-ray-induced extensive air showers form a distinct peak in the gamma-ray energy spectrum. 
\textcolor{red}{
The MCSs presented in Fig.~\ref{fig:SPRatio_B} indicate that 
the ratio $R_{\rm SP}$ at 511\,keV remains as high as approximately 0.86 at sea level, even when the spectrum is counted in 10\,keV bins.
}
However, in ground-based observations, the intensity of the ambient radiation background is, in most cases, overwhelmingly greater than that of the 511\,keV gamma-ray excess.
Consequently, observations of positron-annihilation gamma rays in extensive air showers have rarely been reported, and it was not self-evident that this excess could be used for practical measurements, such as calibrating the energy of a scintillator. 
\par In this study, by using an appropriate observation altitude together with an air-shower trigger, we demonstrate experimentally that the 511\,keV gamma rays associated with extensive air showers can be detected with a NaI(Tl) scintillation detector. In addition, we show that these gamma rays can be used for the energy calibration of NaI(Tl) scintillation detectors. We first present measurements performed near sea level using a compact air-shower array as the trigger for the NaI(Tl) detector.
\subsection{Experimental setup}
A measurement was conducted at the Mimomi Campus of the College of Industrial Technology, Nihon University (altitude: approximately 24\,m above sea level; atmospheric depth: approximately 1030~g\,cm$^{-2}$; latitude: $35^\circ41'$~N, longitude: $140^\circ03'$~E), Narashino, Chiba, Japan.
In this experiment, gamma rays associated with extensive air showers were measured using a \textcolor{red}{7.6-cm-diameter} NaI(Tl) scintillation detector operated in coincidence with trigger signals from a compact air-shower array consisting of five scintillation detectors.
%
%\par The air-shower array was installed on the Mimomi Campus of Nihon University (altitude: approximately 24\,m above %sea level; atmospheric depth: approximately 1030~g\,cm$^{-2}$; latitude: $35^\circ41'$~N, longitude: $140^\circ03'$~E). 
\par The air-shower array consisted of five plastic scintillation detectors, each having an active area of 0.5\,m$^2$ and a thickness of 3~cm (Fig.~\ref{fig:NU_AS_detector}). The detectors were deployed within an area of approximately $20 \times 20$\,m$^2$ (Fig.~\ref{fig:NU_AS_fig}).
A \textcolor{red}{7.6-cm-diameter} $\times$ \textcolor{red}{7.6-cm-long} NaI(Tl) scintillation detector (OKEN type 1212/DM) was installed near the core of the air-shower array. As shown in Fig.~\ref{fig:NU_NaI}, the detector was surrounded by 5 cm-thick lead shielding to suppress the environmental radiation background.
\par The data acquisition (DAQ) system is illustrated in Fig.~\ref{fig:DAQ_NU}. The analog signals from the photomultiplier tubes (PMTs) of the air-shower detectors were divided into two branches. One branch was digitized using a charge-integrating analog-to-digital converter (ADC) to record the detector signals. The other branch was sent to discriminator circuits to reject electronic noise and generate digital logic signals for the trigger.
The discriminator outputs from the five detectors were summed using an analog summing circuit, and the summed signal was passed through an additional discriminator to generate the trigger signal for the air-shower array. In the present experiment, data were recorded when signals from at least two of the five detectors were detected simultaneously (any-two trigger), as illustrated in Fig.~\ref{fig:DAQ_NU}(a). The trigger rate was approximately \textcolor{red}{14.6\,mHz}, and data collected over an effective observation period of approximately \textcolor{red}{49.2~days} were used in the analysis.
\par The PMT signal from the NaI(Tl) detector was integrated by a preamplifier, processed by a pole-zero cancellation (PZC) circuit and a shaping amplifier, and subsequently digitized using a 16-bit peak-hold ADC. The trigger signal generated by the air-shower array was used as the gate signal for the ADC, and the digitized pulse heights were recorded by a personal computer.
%
%%%%%%%%%%%%%%%%%%%%%%%%
%
\subsection{Observed air showers}
To investigate the characteristics of the observed air showers, MCSs reproducing the experimental configuration were carried out and compared with the experimental data.
\par Extensive air showers were generated using the CORSIKA package (version 7.6400)~\cite{CORSIKA}, following the same procedure described in Section~\ref{subsec:MCsetting}. The simulation parameters are summarized in Table~\ref{tb:SIM_setting_train2}. The observation altitude was set to 24\,m above sea level, corresponding to the location of the experiment. Only showers with core positions within a radius of 75\,m from the core of the air-shower array were considered. To improve the computational efficiency, each simulated air shower was reused 50 times by randomly changing the shower-core position.
% and azimuthal orientation. 
In total, $1.425\times10^{9}$ events were generated, corresponding to approximately 4.3\,days of observation.
\par The responses of the air-shower detectors and the NaI(Tl) scintillation detector to the secondary particles were simulated using Geant4 (version~10.05.p01)~\cite{Geant4_2003,Geant4_2006,Geant4_2016}.
\begin{table}[h]
\caption{Simulation parameters for the comparison with the sea-level experiment.}
\label{tb:SIM_setting_train2}

\begin{tabular}{ll}
\hline\noalign{\smallskip}
%Simulation code &
%CORSIKA (version 7.6400)~\cite{CORSIKA} for air-shower generation \\
%&
%Geant4 (version 10.05.p01)~\cite{Geant4_2003,Geant4_2006,Geant4_2016}  for detector response \\
Primary spectrum and composition &
Shibata model~\cite{APJ_Shibata} \\
Primary energy &
1\,TeV--10\,PeV \\
Zenith angle &
$\leq60^{\circ}$ \\
Shower-core position &
Within 75\,m of the array core \\
High-energy hadronic model &
SIBYLL 2.3c \\
Low-energy hadronic model &
FLUKA (2011.2x) \\
Electromagnetic model &
EGS4 \\
Tracking thresholds &
$\gamma$, $e^{\pm}$: 100\,keV \\
&
Hadrons: 300\,MeV \\
&
Muons: 300\,MeV \\
Observation altitude &
24\,m (Mimomi Campus, Nihon University) \\
\noalign{\smallskip}\hline
\end{tabular}
\end{table}

\subsubsection{Primary cosmic-ray energy}
To estimate the energy of the air shower, the sum of the particle counts measured by all detectors was used.
At first we convert the ADC output of each air-shower detector into the corresponding number of charged particles.
\textcolor{red}{
We converted each AS detector's ADC output into the number of charged particles by fitting the measured ADC distribution with a Landau function and taking its most probable value (MPV) as the single-particle signal.
}
%The ADC distributions for triggered events were fitted with a Landau function, and the most probable value 
%(MPV) was defined as the signal produced by a single particle. 
%This calibration was used to convert the ADC output into the number of particles.
%
Fig.~\ref{fig:NU_AS_CHAR}(a) shows the resulting particle distribution for AS detector No.~3. The blue curve represents the fitted Landau distribution with the MPV normalized to one particle and reproduces the measured distribution well.
The same calibration procedure was applied to the MCS. The energy-loss distribution in each detector was obtained under the same trigger conditions as those used in the experiment, and the MPV was defined as the signal corresponding to one particle. The resulting most probable energy loss for a single particle was approximately 5.8\,MeV.
\par For events satisfying the any-four trigger condition (i.e., signals recorded in at least four of the five AS detectors), the distribution of the total number of particles recorded by the AS array is shown in Fig.~\ref{fig:NU_AS_CHAR}(b). The black points represent the experimental data, whereas the blue histogram shows the MCS results. Both distributions exhibit an MPV of approximately eight particles and are in reasonable agreement.
The corresponding primary cosmic-ray energy distribution obtained from the MCS is shown in Fig.~\ref{fig:NU_AS_CHAR}(c).
The average $\log_{10}(E/{\rm eV})$ of this distribution is approximately $14.6$, indicating that the observed air showers are predominantly produced by primary cosmic rays with energies of approximately 400\,TeV.
\subsection{Gamma-ray energy spectrum}
Next, we present the gamma-ray energy spectra acquired using the NaI(Tl) scintillation detector.
\par As a reference, the environmental radiation background at the observation site was first measured using the self-trigger mode of the NaI(Tl) detector. The data acquisition system shown in Fig.~\ref{fig:DAQ_NU}(b) was used for this measurement. The resultant energy spectrum is presented in Fig.~\ref{fig:NU_NaI_spectra}(a). 
Prominent photopeaks corresponding to the 1460\,keV gamma rays from naturally occurring $^{40}$K and the 609\,keV gamma rays from $^{214}$Bi are clearly observed.
\textcolor{red}{
The energy resolution of the measurement system was determined from the peaks of environmental radiation observed in self-triggered data, in which the data acquisition was triggered by the NaI(Tl) detector itself. The 609\,keV peak of $^{214}$Bi and the 1460\,keV peak of $^{40}$K were fitted with Gaussian functions, and the standard deviations $\sigma$ were obtained. The resolution was parameterized as
\begin{equation}
    \sigma(E)=\sqrt{a^{2}E^{2}+b^{2}E},
\label{eq:Eres}
\end{equation}
where $E$ and $\sigma$ are in keV, and $a$ and $b$ were determined from the two peaks. 
We obtained $a=0.025$ and $b=1.03$\,keV$^{1/2}$, which gives $\sigma(511\,\mathrm{keV})=26.6$\,keV. 
}
\par Fig.~\ref{fig:NU_NaI_spectra}(b) shows the gamma-ray energy spectrum measured with the NaI(Tl) detector in coincidence with the four-fold trigger of the air-shower array.
\textcolor{red}{
The black histogram shows the experimental results measured during an observation period of 49\,days.
}
Unlike the self-trigger spectrum, the characteristic peaks originating from environmental radioactivity are not observed in the coincidence spectrum. Instead, a distinct excess appears at approximately 511\,keV, indicating the presence of annihilation gamma rays associated with extensive air showers.
\par To quantify the magnitude of the 511\,keV excess, the underlying continuum excluding the excess region was fitted with the function
\begin{equation}
    N(E)=A_EE^{-\gamma},
    \label{eq:pedfunc}
\end{equation}
which is shown by the green curve in Fig.~\ref{fig:NU_NaI_spectra}. 
\textcolor{red}{
Assuming that the counts associated with the 511\,keV excess follow a Gaussian distribution with a mean value of 511\,keV, the entire spectrum was fitted with the sum of a Gaussian function and Eq.~\ref{eq:pedfunc}.
The standard deviation of the Gaussian component was $33.6\pm5.0$\,keV.
The excess count, $n^{\mathrm{exp}}_{\mathrm{excess}}$, 
were defined as the number of events exceeding the fitted continuous spectrum within $\pm 3\sigma$ of the Gaussian distribution.
The counts below the continuum within the same range were defined as the pedestal counts, $n^{\mathrm{exp}}_{\mathrm{ped}}$.
}
Integrating the fitted functions yielded
\textcolor{blue}{
$n^{\mathrm{exp}}_{\mathrm{excess}}=529.1$
and
$n^{\mathrm{exp}}_{\mathrm{ped}}=1361.8$.
}
\par These results are summarized in Table~\ref{tb:NU_exess}. 
The first column lists the data type (experiment or MCS), the second and third columns give the excess and pedestal counts at 511\,keV, respectively, the fourth column lists the corresponding value of $R_{\rm SP}$, and the fifth column gives the S/N ratio.
The S/N ratio, defined as
$
\frac{n^{\mathrm{exp}}_{\mathrm{excess}}}
{\sqrt{n^{\mathrm{exp}}_{\mathrm{ped}}}},
$
was found to be \textcolor{blue}{$14.3 \pm 0.7$}, demonstrating that the 511\,keV excess was detected with high statistical significance. The corresponding value of $R_{\rm SP}$ was measured to be \textcolor{blue}{$0.39\pm0.04$}.
\par
\textcolor{red}{
Note that $R_{\rm SP}$ for the ideal detector in Sec.~\ref{sec:MC_AS_gamma} is defined in 10\,keV bins, whereas that for the experiment is defined within $\pm3\sigma$ of the fitted Gaussian; the two are therefore not directly comparable.
The MCS with the detector response described below was analyzed with the same definition as the experiment.
}
%
%\subsubsection{Verification with MC simulation}
\par
We also calculated the energy spectrum of secondary particles in extensive air showers using the MCS. 
\textcolor{red}{
Fig.~\ref{fig:NU_NaI_spectra}(c) shows the raw MCS spectrum, in which a sharp excess is seen at 511\,keV. The blue histogram in Fig.~\ref{fig:NU_NaI_spectra}(b) shows the spectrum after adding the detector energy resolution and the background component.
The energy deposited in each simulated event was smeared by a Gaussian random number with 
the standard deviation given by $\sigma(E)$ in Eq.~(\ref{eq:Eres}).
The resolution used in the MCS was determined from self-triggered data taken on a different day and was not tuned to the air-shower-triggered data.
In addition, an empirical background component, which is considered to originate from dummy triggers caused by environmental noise, was added to the MCS. Its energy distribution was obtained as the difference between the continuum of the measured spectrum, scaled by a factor of 0.113, and the continuum of the raw MCS spectrum, both described by Eq.~(\ref{eq:pedfunc}) in the energy range of 100--1500\,keV. The parameters were $A_E=31264.0$ and $\gamma=0.99$ for the experiment, and $A_E=515.0$ and $\gamma=0.74$ for the raw MCS. 
The factor 0.113 is the ratio of events that passed the shower trigger in the MCS to those in the experiment.
Because this component was constructed to reproduce the measured continuum, the agreement of the continuum is by construction, and the comparison with the experiment is meaningful only for the 511\,keV excess and its width.
Because particles were tracked only above 100\,keV in the MCS, the comparison is limited to energies above 100\,keV.
The green curve represents the fit using Eq.~(\ref{eq:pedfunc}). 
We defined the fitted excess count using the experimental method.
For the continuum component, we used a curve obtained by multiplying the experimental results as above.
The standard deviation of the Gaussian function was $25.8\pm7.1$\,keV, which agrees with the experimental value ($33.6\pm5.0$\,keV) within the statistical fluctuation.
The fitted excess count was \textcolor{blue}{53.0}, whereas the corresponding pedestal counts estimated from the fitted continuum were \textcolor{blue}{117.7}. The resulting value of \textcolor{blue}{$R_{\rm SP}$ was $0.45\pm0.15$}, which was consistent with the experimental result.
The excess and pedestal counts were obtained within $\pm3\sigma$ of the fitted Gaussian for each spectrum; therefore, the integration ranges differ between the experiment and the MCS.
}
\par These results indicate that the 511\,keV gamma rays originating from positron annihilation in extensive air showers were successfully detected by the coincidence measurement using the compact air-shower array.
\begin{table}[h]
\caption{511\,keV gamma-ray excess in the experiment at Nihon University.}
\label{tb:NU_exess}       % Give a unique label
\begin{threeparttable} 
\begin{tabular}{lllll}
\hline\noalign{\smallskip}
  & Excess  & Pedestal & $R_\mathbf{SP}$ & S/N ratio  \\
  & counts  & counts   &     &    \\
 \hline
 Experiment  & \textcolor{blue}{529.1} & \textcolor{blue}{1361.8}  & \textcolor{blue}{$0.39 \pm 0.04$} &  \textcolor{blue}{$14.3 \pm 0.7$} \\
 MCS  &  \textcolor{red}{53.0} & \textcolor{blue}{117.7}  & \textcolor{blue}{$0.45 \pm 0.15$} & --  \\
  \noalign{\smallskip}\hline
\end{tabular}
\begin{tablenotes}
 \item  The S/N ratio is not given for the MCS because it depends on the observation time (i.e., the number of events), which is arbitrary in the simulation, whereas $R_{\rm SP}$ is independent of it.
\end{tablenotes}
\end{threeparttable} 
\end{table}
%
%
%%%% Norikura Exp. %%%%%%%%%%%%%%%%%%%%%%%%%%%%%%%%%%%%%%%%%%%%%%%%%%%%%
%
\section{Measurement of 511\,keV gamma rays using coincidence triggers from a small plastic scintillator and a NaI(Tl) scintillator at the Norikura Observatory}
\label{sec:Exp_Norikura}
Experiments to measure 511\,keV gamma rays at higher elevations were also conducted at the Norikura Observatory of the Institute for Cosmic Ray Research (ICRR) of the University of Tokyo, located at 2770\,m above sea level (atmospheric depth: approximately 740~g\,cm$^{-2}$; latitude: $36^{\circ}06'$~N, longitude: $137^{\circ}33'$~E).
\subsection{Experimental setup}
\label{subsec:NorikuraSetup}
The experimental setup is shown in Fig.~\ref{fig:Norikura_NaI}. A \textcolor{red}{7.6-cm-diameter} $\times$ \textcolor{red}{7.6-cm-long} NaI(Tl) scintillation detector (SCIONIX, 76B76/3-E2) was used and was surrounded by 5 cm-thick lead shielding to reduce the environmental radiation background.
A plastic scintillation detector(PL-scinti) with dimensions of $40~\mathrm{cm} \times 45~\mathrm{cm} \times 5~\mathrm{mm}$ was installed above the NaI(Tl) detector. The photomultiplier output from the NaI(Tl) detector was integrated with a charge-sensitive preamplifier, processed by a PZC circuit and a shaping amplifier, and subsequently digitized using a peak-hold ADC.
\par The NaI(Tl) detector was operated both in self-trigger mode and in coincidence with the plastic scintillation detector. Thus, gamma-ray energy spectra were recorded for both independent NaI(Tl) triggers and events synchronized with charged particles passing through the plastic scintillator.
\par The entire detector system was enclosed in a simple weatherproof housing constructed from 3 mm-thick Delanium panels, consisting of a plastic core sandwiched between two aluminum sheets. This enclosure protected the detectors from rain and wind while suppressing rapid temperature increases caused by direct solar radiation.
\subsection{Simulation settings}
MCSs were also carried out to estimate the intensity of the 511\,keV gamma rays expected from extensive air showers.
Air showers were generated under the conditions described in Table~\ref {tb:SIM_setting_train3}, and the secondary particles reaching the observation level of the Norikura Observatory were recorded. 
These secondary particles were then used as input to the Geant4 detector model shown in Fig.~\ref{fig:Norikura_NaI} to calculate the energy deposited in the detectors.
\par As shown in Fig.~\ref{fig:GammaLateral_Norikura}, approximately 85\% of the 511\,keV gamma rays are contained within 1~km of the shower core. 
In addition, the value of  $R_\mathbf{SP}$ remains nearly constant within this radius.
Therefore, in the present simulation, primary cosmic rays were injected randomly over a circular area with a radius of 1~km centered on the detector. 
A total of $4.5\times10^{6}$ primary events were simulated.
\par Because the active areas of the PL-scinti (0.18\,m$^{2}$) and the NaI(Tl) detector ($5.8\times10^{-3}$\,m$^{2}$) are extremely small compared with the simulated primary area, each simulated air shower was reused $10^5$ times with randomly varied core positions to improve the computational efficiency.
\begin{table}[h]
\caption{Simulation parameters for the Monte Carlo calculation at the Norikura Observatory.}
\label{tb:SIM_setting_train3}
\begin{tabular}{ll}
\hline\noalign{\smallskip}
%\hline
%Simulation code &
%CORSIKA (version 7.6400)~\cite{CORSIKA} for air-shower generation \\
%&
%Geant4 (version 10.05.p01)~\cite{Geant4_2003,Geant4_2006,Geant4_2016} for detector response \\
Primary spectrum and composition &
Shibata model~\cite{APJ_Shibata} \\
Primary energy &
100\,GeV--10\,PeV \\
Zenith angle &
$\leq60^{\circ}$ \\
Shower-core position &
Within 1000\,m of the NaI(Tl) detector \\
High-energy hadronic model &
SIBYLL 2.3c \\
Low-energy hadronic model &
FLUKA (2011.2x) \\
Electromagnetic model &
EGS4 \\
Tracking thresholds &
$\gamma$, $e^{\pm}$: 100\,keV \\
&
Hadrons: 300\,MeV \\
&
Muons: 300\,MeV \\
Observation altitude &
2770\,m (Norikura Observatory) \\
\noalign{\smallskip}\hline
\end{tabular}
\end{table}
\subsection{Gamma-ray energy spectrum}
Fig.~\ref{fig:Norikura_NaI_ESpec} shows the gamma-ray energy spectra acquired using the NaI(Tl) scintillation detector. 
\textcolor{red}{
The black histograms show the experiment results.
}
The total observation time was approximately 1\,h. 
\textcolor{red}{
The upper histogram in Fig.~\ref{fig:Norikura_NaI_ESpec}(a) represents the spectrum recorded in the self-trigger mode of the NaI(Tl) detector ("without-PL-scinti mode"), whereas the lower black histogram shows the spectrum obtained in coincidence with the PL-scinti("with-PL-scinti mode").
}
\par 
\textcolor{red}{
In the self-trigger spectrum,
there is a noise distribution in the low-energy region caused by ambient radiation,
but clear peaks are observed at 1460\,keV (from naturally occurring $^{40}$K) and at 511\,keV.
}
In contrast to the measurements performed at sea level at Nihon University, where the 511\,keV peak was not clearly visible in the self-trigger spectrum, the peak is readily observed in the spectrum acquired at the Norikura Observatory. 
This enhancement is attributed to a larger flux of secondary gamma rays at the higher observation altitude. 
\par In addition, because PL-scinti has relatively low sensitivity to gamma rays, some of the coincident events are caused by electrons or muons in the air shower. Nevertheless, the 511\,keV excess remains sufficiently prominent and clearly observable because the active area of the PL-scinti is approximately 31 times greater than that of the NaI(Tl) scintillation detector. Consequently, the number of events in which a charged shower particle impacts the PL-scinti while a 511\,keV gamma ray simultaneously strikes the NaI(Tl) scintillation detector is sufficiently large.
\par
\textcolor{red}{
To estimate the excess strength in the without-PL-scinti mode, we fitted the distribution in the region excluding the excess around 511\,keV with the sum of the function given in Eq.~\ref{eq:pedfunc} and an exponential function $N(E)=\alpha \exp(-E/\lambda)$; the resulting fitted value was used as the estimate of the pedestal level.
We then modeled the excess at approximately 511\,keV with a Gaussian function centered at 511 keV, and fitted the entire spectrum as the sum of the Gaussian and continuum components.
The green curve in Fig.~\ref{fig:Norikura_NaI_ESpec}(a) shows the continuum component.
The parameters were $A_E=3.1 \times 10^6$ and $\gamma=1.4$ for Eq.~\ref{eq:pedfunc}, and $\alpha=90069.5$ and $\lambda=67.5$.
We separated the pedestal and excess contributions using the fitted Gaussian and continuum curves, following the same procedure described in Section~\ref{sec:Exp_NU}.
}
The red curve shows the fitted Gaussian component describing the 511\,keV excess.
\textcolor{red}{
The standard deviation of the Gaussian function was $20.7 \pm 0.7$\,keV.
For the spectrum recorded in coincidence with the PL-scinti, we used only Eq.~\ref{eq:pedfunc}  to estimate the continuous component.
The parameters were $A_E=36650.9$ and $\gamma=3.0$.
The standard deviation of the Gaussian function was $15.0 \pm 1.3$\,keV.
}
\par Integrating the fitted functions over $\pm3\sigma$ of the fitted Gaussian range yielded an excess count of \textcolor{blue}{3765.4} and a pedestal count of \textcolor{blue}{7392.0} for the self-trigger measurement. The corresponding value of $R_{\rm SP}$ was \textcolor{blue}{$0.51  \pm 0.02$} , and the S/N ratio was \textcolor{blue}{$43.8 \pm 0.8$}.
\par For the events recorded in coincidence with the PL-scinti, the measured values were \textcolor{blue}{$R_{\rm SP}=1.02 \pm 0.15$} and \textcolor{blue}{$\mathrm{S/N}=13.4 \pm 1.1$}. Although both the pedestal and excess count decreased because of the coincidence requirement, the 511\,keV excess remained statistically significant. 
In addition, the energy peaks originating from environmental radioactivity, such as the 1460\,keV line from $^{40}$K, disappeared almost completely. 
%Within the statistical uncertainties, the measured values of $R_{\rm SP}$ with and without the coincidence requirement are %mutually consistent.
%
\par This behavior can be explained on the basis of the detector geometry. Because the sensitive area of the PL-scinti is much larger than that of the NaI(Tl) detector, only a small fraction of charged particles traverse both detectors simultaneously, even when they belong to the same extensive air shower.
\par To verify this interpretation, we reproduced the experimental configuration by MCS. 
 \textcolor{red}{
The resulting NaI(Tl) energy spectra are shown in Fig.~\ref{fig:Norikura_NaI_ESpec}(a) as the blue histogram and Fig.~\ref{fig:Norikura_NaI_ESpec}(b). 
The MCS continuum was scaled by factors of approximately 0.42 (without-PL-scinti) and 3 (with-PL-scinti), which were determined from the intensity above 700\,keV, where the effect of noise is minimal. The scaled spectra are shown in Fig.~\ref{fig:Norikura_NaI_ESpec}(a), and the same factors were used for the pedestal counts in Table~\ref{tb:Norikura_exess}.
For the with-PL-scinti mode, the shape of the continuum in the MCS agrees with that of the experiment, as shown in Fig.~\ref{fig:Norikura_NaI_ESpec}(a), and only a scale factor of approximately 3 was needed to match the intensity; no background component was added.
The pedestal counts of the MCS in Table~\ref{tb:Norikura_exess} were obtained with this scale factor. 
For the without-PL-scinti mode, the low-energy exponential component could be determined only from the experimental data; the continuum was therefore normalized to the experiment (factor of approximately 0.42), and the comparison with the experiment is meaningful only for the 511\,keV excess and its width.
Since the pedestal of the MCS was obtained by scaling the experimental continuum, the comparison of $R_{\rm SP}$ tests the intensity of the 511\,keV excess relative to the continuum normalized using the scale factor.
Fig.~\ref{fig:Norikura_NaI_ESpec}(b) shows the result with the raw MC data.
There is a sharp peak at 511\,keV.
As in Section~\ref{sec:Exp_NU}, we added fluctuations due to the detector’s energy resolution to the raw MCS data. To measure the energy resolution, we used self-triggered events when the 1460\,keV gamma-ray peak from $^{40}$K and the 609\,keV peak from $^{214}$Bi were visible.
The resulting low-energy resolution can be expressed by Eq.~\ref{eq:Eres}, with parameters $a = 0.017$ and $b = 0.56$\,keV$^{1/2}$; the resolution at 511\,keV is approximately 15.4\,keV.
Furthermore, we estimated the background noise intensity in the low-energy region of the without-PL-scinti mode using the exponential distribution derived from the experimental results.
The standard deviation of the Gaussian component was $17.4 \pm 0.6$\,keV and 
$14.4 \pm 1.8$\,keV for the without-PL-scinti mode and the with-PL-scinti mode, respectively.
The result for the with-PL-scinti mode was consistent with the experimental value ($15.0\pm1.3$\,keV), whereas that for the without-PL-scinti mode was smaller than the experimental value ($20.7\pm0.7$\,keV).
}
For the without-PL-scinti mode, the simulated excess count at 511\,keV was approximately \textcolor{blue}{$2241.2$}, whereas it decreased to approximately \textcolor{blue}{$465.9$} when the coincidence condition was applied. 
The excess count decreased by a factor of approximately 4.8 owing to the coincidence requirement, whereas the pedestal counts decreased by approximately \textcolor{blue}{5.3}, so that $R_{\rm SP}$ increased from \textcolor{blue}{$0.86\pm0.04$ to $0.94\pm0.09$}.
\textcolor{red}{
The excess and pedestal counts were integrated over $\pm3\sigma$ around 511\,keV of the fitted Gaussian.
The integration ranges therefore differ between the experiment and the MCS (467.9--\textcolor{blue}{553.9}\,keV for the MCS with-PL-scinti mode).
The $R_{\rm SP}$ for the with-PL-scinti mode was consistent with the experimental value, whereas that for the without-PL-scinti mode was significantly larger than the experimental value.
The disagreement for the without-PL-scinti mode may be attributed to low-energy environmental radiation recorded simultaneously with the 511\,keV gamma rays. 
In the experiment, the pulse height is taken by a peak-hold ADC after shaping, so that pulses from low-energy gamma rays (of the order of 10\,keV) arriving within the shaping time are added to those of the 511\,keV gamma rays. 
Such pile-up would broaden the 511\,keV peak and reduce $R_{\rm SP}$, consistent with the larger width (20.7\,keV) and the smaller \textcolor{blue}{$R_{\rm SP}$ (0.51)} observed in the experiment than in the MCS (17.4\,keV and \textcolor{blue}{0.86}). 
In the MCS, the background was added only as an independent component, and particles below 100\,keV were not tracked; therefore, this effect is not included. 
For the with-PL-scinti mode, where the counting rate is low, the MCS reproduces the experimental width and $R_{\rm SP}$ within the uncertainties, which supports this interpretation. A quantitative evaluation of this effect is left for future work.
%For the without-PL-scinti case, background intensity from environmental radiation other than that %originating from AS is presumed to be a source of error.
}
The results, which are summarized in Table~\ref{tb:Norikura_exess}, indicate that the PL-scinti coincidence does not significantly suppress the detection of 511\,keV gamma rays associated with extensive air showers. Instead, it effectively rejects events originating from environmental radioactivity while preserving the air-shower signal.
\textcolor{red}{
Furthermore, the coincidence experiment result with the PL scintillator reproduces the experimental distribution even without additional background noise.
This agreement demonstrates that coincidence between the PL-scinti and the NaI(Tl) detector is sufficient to efficiently select extensive-air-shower events.
}
\begin{table}[h]
\caption{Measured and simulated 511\,keV gamma-ray excesses in the Norikura experiment.}
\label{tb:Norikura_exess}
\begin{threeparttable} 
\begin{tabular}{lcccc}
\hline\noalign{\smallskip}
   & Excess  & Pedestal & $R_\mathbf{SP}$ & S/N ratio  \\
  & counts  & counts   &     &    \\
\hline
 Experiment & & & & \\
 without-PL-scinti & \textcolor{blue}{3765.4}  & \textcolor{blue}{7392.0}  &  \textcolor{blue}{$0.51  \pm 0.02$} &  \textcolor{blue}{$43.8 \pm 0.8$} \\
 with-PL-scinti & \textcolor{blue}{176.4} & \textcolor{blue}{172.2} & \textcolor{blue}{$1.02 \pm 0.15$} &   \textcolor{blue}{$13.4  \pm 1.1$}\\
 MCS  & & & & \\
without-PL-scinti  &  \textcolor{blue}{2241.2}  & \textcolor{blue}{2611.3} & \textcolor{blue}{$0.86  \pm 0.04$}   & --  \\
with-PL-scinti       &   \textcolor{blue}{465.9}    &  \textcolor{blue}{494.1}  & \textcolor{blue}{$
0.94\pm 0.09$}  &  --  \\

\noalign{\smallskip}\hline
\end{tabular}
\begin{tablenotes}
 \item The excess count of the MCS is the simulated counts. The pedestal counts of the MCS were obtained by scaling the continuum (see text). 
  \item The S/N ratio is not given for the MCS because it depends on the observation time (i.e., the number of events), which is arbitrary in the simulation, whereas $R_{\rm SP}$ is independent of it.
\end{tablenotes}
\end{threeparttable} 
\end{table}
\subsection{Demonstration of detector gain monitoring using the 511\,keV gamma-ray peak}
As an example of the practical use of the 511\,keV annihilation peak, we investigated whether variations in the detector gain of the NaI(Tl) scintillation detector could be monitored using changes in the position of the 511\,keV peak.
Fig.~\ref{fig:Norikura_T_avADC} shows the dependence of the ADC channel corresponding to the 511\,keV peak on the ambient temperature. First, the ADC value of the 511\,keV peak was determined from the spectrum accumulated over each 1\,h interval. The data were then grouped into 2$^\circ$C temperature bins; the mean peak position in each bin is shown by the black points.
The data were collected over approximately 886\,h between July~19 and September~13, 2016, during which the ambient temperature varied from approximately 2$^\circ$C to 20$^\circ$C.
The solid line represents the best linear fit, with a slope of $-9.3$ ADC channels/$^\circ$C and an intercept of $4.2\times10^{3}$ ADC channels. The corresponding temperature coefficient of the detector system was approximately $-0.2\%/^\circ$C.
Notably, the NaI(Tl) detector was housed in a weatherproof enclosure to protect it from rain and wind. Therefore, the measured temperature corresponds to the ambient air temperature rather than to the crystal temperature itself.
\par Nevertheless, the measured temperature coefficient is consistent with previously reported temperature characteristics of NaI(Tl) scintillation detectors within the experimental uncertainty~\cite{Knoll,MM2006,KD2009}. 
These results demonstrate that the naturally occurring 511\,keV peak associated with extensive air showers can be used to monitor and correct long-term gain variations of NaI(Tl) detectors operated under outdoor conditions.
\section{Summary}
It has long been recognized that 511\,keV gamma rays produced by positron annihilation are present among the secondary particles of extensive air showers, and several observations at high altitudes and in the upper atmosphere have been reported. 
However, measurement results at lower altitudes, particularly at sea level, have rarely been reported because the peak is buried in the ambient radiation background.
In this study, we demonstrated through both MCSs and experimental measurements that the 511\,keV annihilation peak can be efficiently detected using appropriate coincidence triggers. The simulations showed that, although both the total number of secondary particles and the intensity of the 511\,keV excess decrease with increasing atmospheric depth, the ratio of the annihilation peak to the background continuum within an air shower remains nearly independent of the observation altitude. Consequently, a distinct 511\,keV excess is expected even at sea level.
At sea level, coincidence measurements between an air-shower array with a five-detector plastic-scintillator and a \textcolor{red}{7.6\,cm $\times$ 7.6\,cm} NaI(Tl) scintillation detector yielded a 511\,keV excess with an S/N ratio of approximately \textcolor{blue}{$14.3 \pm 0.7$ after 49\,days  of observation.}
At the observatory  located on 2770\,m above sea level, coincidence measurements using only a small plastic scintillation detector and the NaI(Tl) detector surrounded by lead blocks effectively suppressed the environmental radiation background, allowing a 511\,keV excess with an S/N ratio of \textcolor{blue}{$13.4  \pm 1.1$} to be detected in only approximately 1\,h of observation.
A significant contribution appears to arise from 511 keV gamma rays produced not only in the air shower itself but also through interactions of electromagnetic particles with the lead block.
\par We also demonstrated that the naturally occurring 511\,keV annihilation peak can be used to monitor the gain variation of a NaI(Tl) detector under outdoor operating conditions. This capability enables long-term energy calibration without using radioactive calibration sources.
To the best of our knowledge, this work is the first experimental demonstration that the 511\,keV gamma rays naturally produced in extensive air showers can be used as an energy-calibration reference for crystal scintillation detectors. This method is particularly useful for long-term gamma-ray and cosmic-ray observations, especially at high-altitude observatories, because it provides a simple and low-cost approach for continuous detector calibration.
%
%
%%%%%%%%%%%%%%%%%%%%%%%%%%%%%%%%%%%%%%%%%%%%%%%%%%%%%%%%%%%%%%%%%%%%%%%%%%%%%%%%%%%%%%%%%%%%%%
\section*{Acknowledgment}
The observations were carried out at the Norikura Observatory of ICRR, the University of Tokyo. 
We gratefully acknowledge the staff of the Norikura Observatory for their invaluable support and assistance with the observations. 
We also acknowledge the College of Industrial Technology, Nihon University, for providing a measurement site used in this study.
%
%%%%%%%%%%%%%%%%%%%%%%%%%%%%%%%%%%%%%%%%%%%%%%%%%%%%%%%%%%%%%%%%%%%%%%%%%%%%%%%%%%%%%%%%%%%%%%%%%

%
%
%\printbibliography %Prints bibliography

\bibliographystyle{elsarticle-num}  % NIM-A用numericスタイル
\bibliography{ref}                   % ref.bibを参照
\newpage
\input{Figures}
\end{document}

%% file: Figures.tex
%
%%% Fig.1 %%%%%%%%%%%%%%%%%%%%%%%%%%%%
%
\begin{figure}[!hbt]
\includegraphics[width=12cm,angle=0]{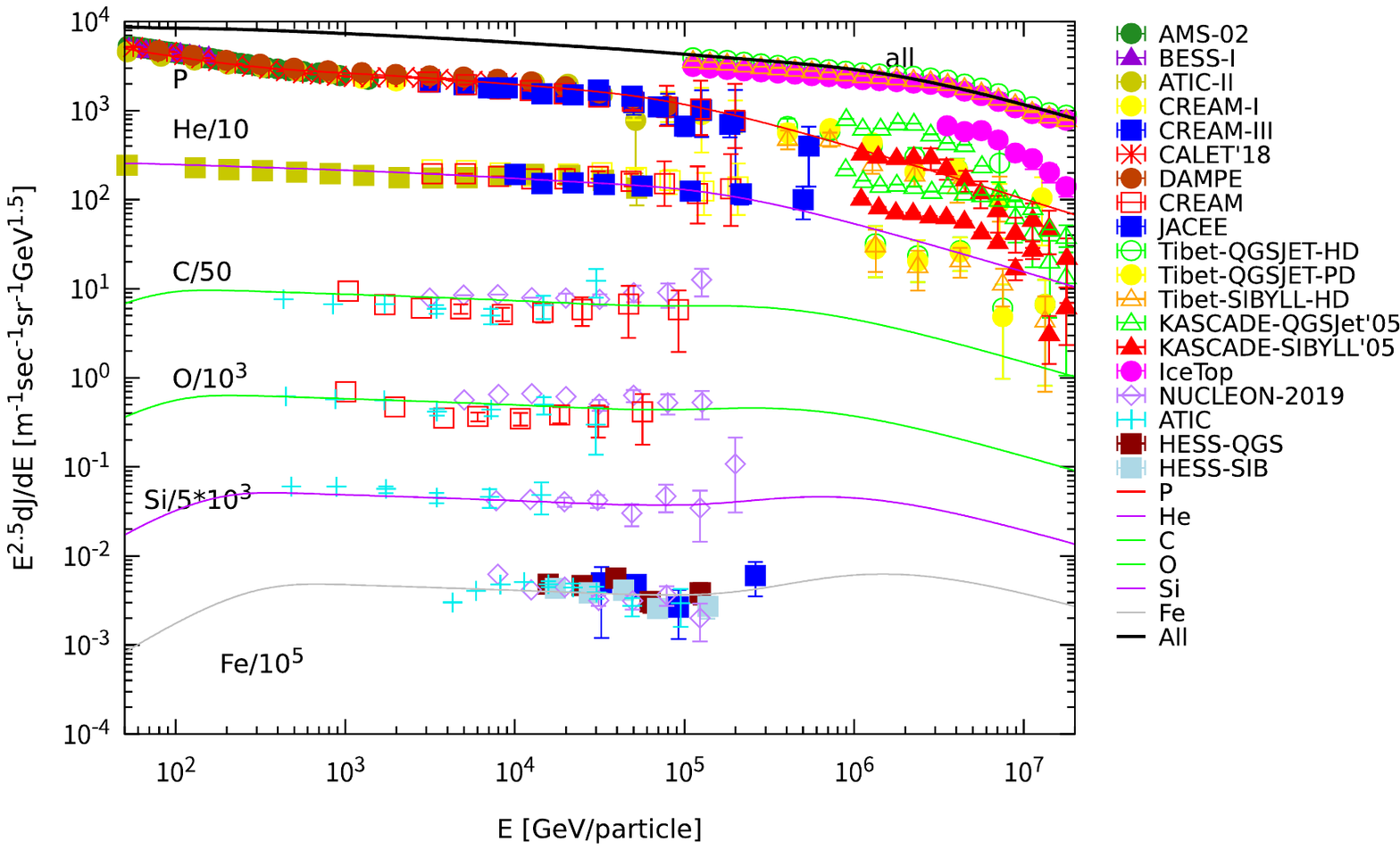}\par
\vspace{2cm}
   \caption{
   Primary CR composition model used in the Monte Carlo simulation with other experiments
(AMS-02~\cite{AMS-02exp}, BESS~\cite{BESS-Iexp}, ATIC~\cite{ATIC2, ATICexp}, CREAM~\cite{CREAM-III, CREAM-Iexp}, CALET~\cite{CALET_PRL_2019}, DAMPE~\cite{DAMPE},
JACEE~\cite{JACEE}, KASCADE~\cite{KASCADE2005exp}, IceTop~\cite{ICE-TOP}, NUCLEON~\cite{NUCLEON2019exp}, HESS~\cite{HESS2016}).
Colored solid lines show the spectra predicted by Shibata's model~\cite{APJ_Shibata}.
}
 \label{fig:CR_spectrum}
 \end{figure}
%
%%% Fig.2 %%%%%%%%%%%%%%%%%%%%%%%%%%%%
%
\begin{figure}[!hbt]
\includegraphics[width=14cm,angle=0]{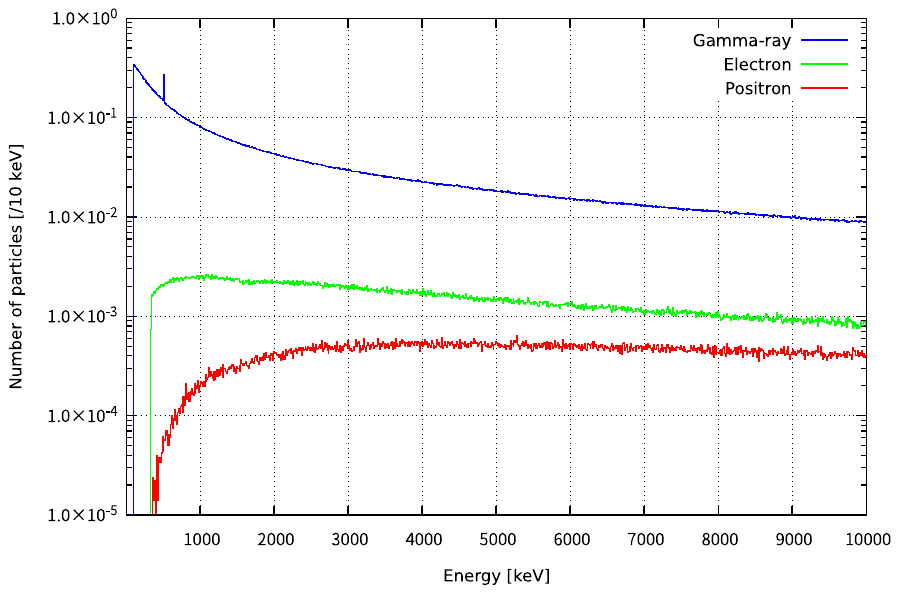}\par
\vspace{-5cm}
   \caption{
   Energy spectra of secondary electrons, positrons, and gamma rays in an air shower at the Norikura Observatory (2,770\,m).
   }
 \label{fig:Espectrum_Norikura}
 \end{figure}
%
%%% Fig.3 %%%%%%%%%%%%%%%%%%%%%%%%%%%%
%
\begin{figure}[htbp]
 \begin{minipage}{0.7\hsize}
  \vspace{-3cm}
   \begin{center}
    \includegraphics[width=10.cm,angle=0]{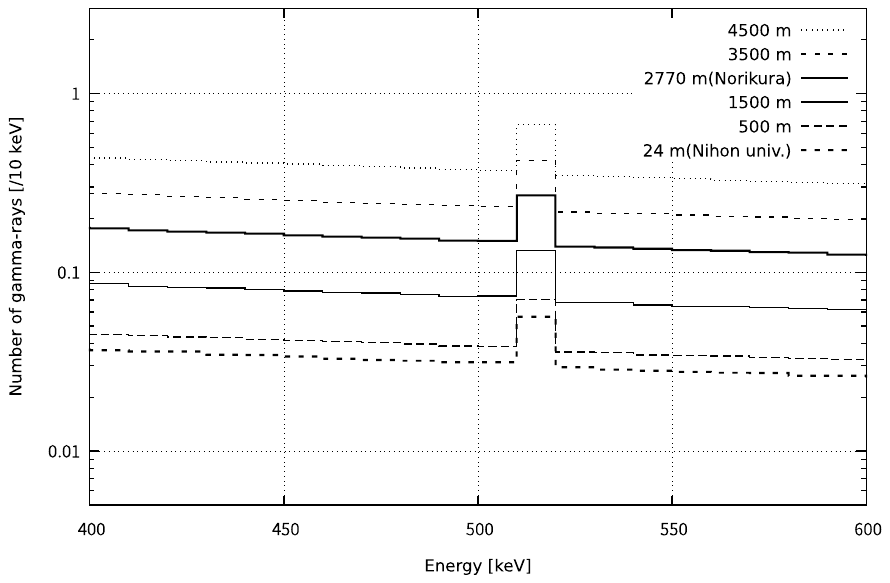}
    \vspace{-5cm}
     \subcaption{Gamma-ray energy spectra}
     \label{fig:SPRatio_A}
   \end{center}
 \end{minipage}
  \begin{minipage}{0.7\hsize}
   \vspace{-3cm}
    \begin{center}
     \includegraphics[width=10.cm,angle=0]{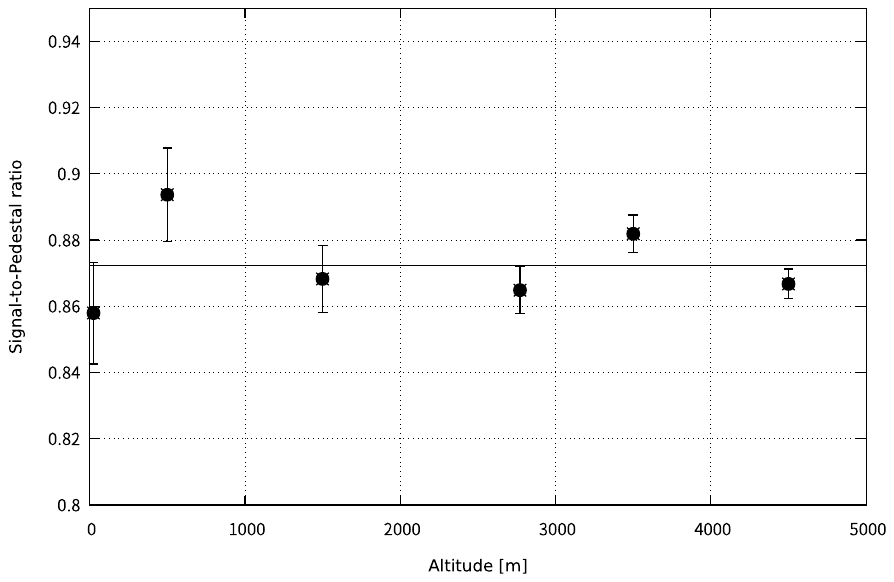}
      \vspace{-5cm}
      \subcaption{Signal-to-pedestal ratio in the 511\,keV bin of Fig.(a).}
      \label{fig:SPRatio_B}
   \end{center}
  \end{minipage}
  \caption{
  Variation in the intensity of the 511\,keV peak with altitude.
 Figure (a) shows gamma-ray energy spectra at six altitudes ranging from 24\,m to 4,500\,m.
 Figure (b) shows the ratio of the excess counts to the pedestal value at 511\,keV in Fig.(a).
 The ratio was calculated using the counts in the 511\,keV bin and the average counts in the two adjacent bins.
  The solid line shows the average of the six data points.
    }
 \label{fig:SPRatio}
 \end{figure}
%
%%% Fig.4 %%%%%%%%%%%%%%%%%%%%%%%%%%%%
%
\begin{figure}[htbp]
    \includegraphics[width=14cm,angle=0]{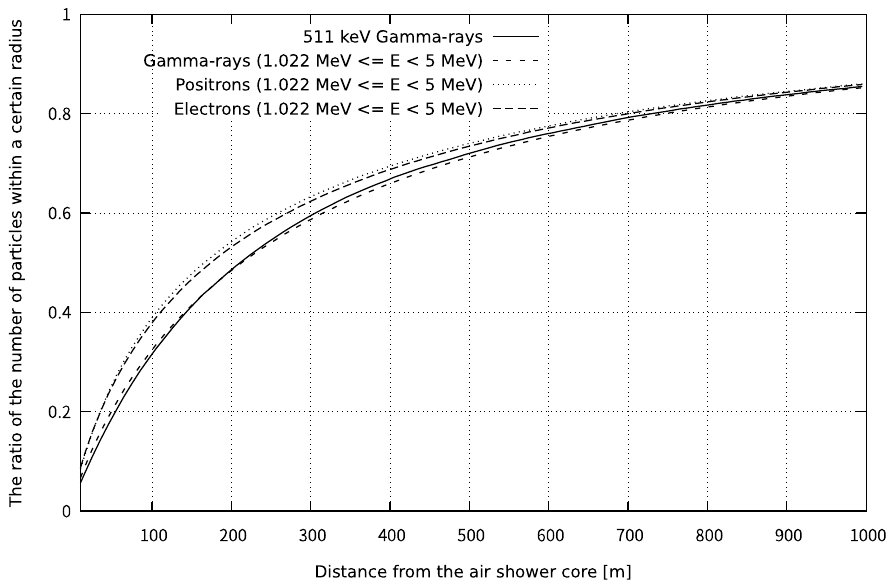}
      \vspace{-5cm}
   \caption{
   Lateral spread distribution of electromagnetic particles at the Norikura altitude.
The horizontal axis shows the distance from the air shower core and the vertical axis shows the ratio of particle counts within a certain radius.
The solid line shows 511\,keV gamma rays; the dashed line shows gamma rays ranging from 1.022\,MeV to 5\,MeV; the dotted line shows positrons ranging from 1.022\,MeV to 5\,MeV; and the long dashed line shows electrons ranging from 1.022\,MeV to 5\,MeV.
  }
 \label{fig:GammaLateral_Norikura}
 \end{figure}
%
%%% Fig.5 %%%%%%%%%%%%%%%%%%%%%%%%%%%%
%
\begin{figure}[htbp]
 \begin{minipage}{0.7\hsize}
  \vspace{-5cm}
   \begin{center}
    \includegraphics[width=10.cm,angle=0]{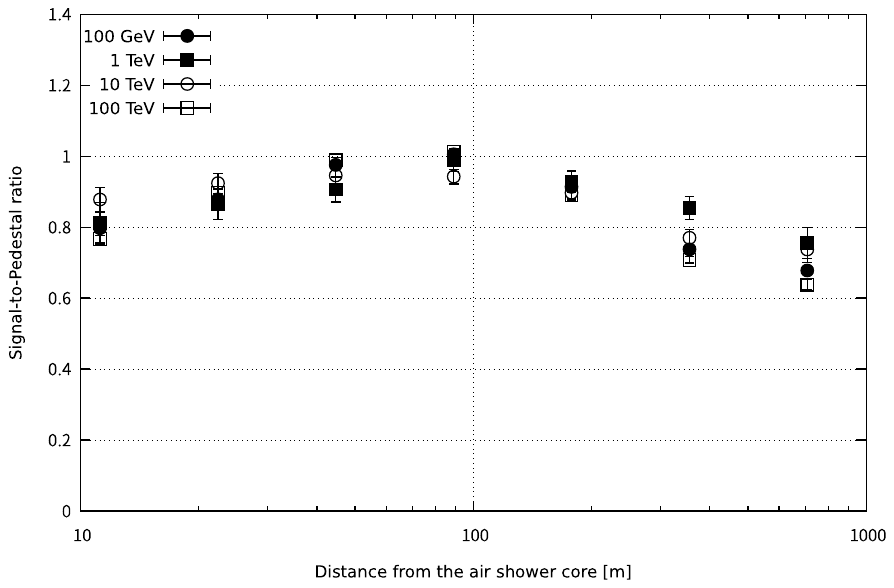}
    \vspace{-5cm}
     \subcaption{Lateral variation in the Signal-to-pedestal ratio for vertical proton showers of fixed primary energy. The black circles show results for 100\,GeV protons,  the black squares for 1\,TeV  protons,  the white-outlined circles show results for 10 TeV protons, and the white-outlined squares represent results for 100 TeV protons.}
     \label{fig:Lateral_Rsp_Norikura_A}
   \end{center}
 \end{minipage}
  \begin{minipage}{0.7\hsize} 
  \vspace{-3cm}
   \begin{center}
    \includegraphics[width=10.cm,angle=0]{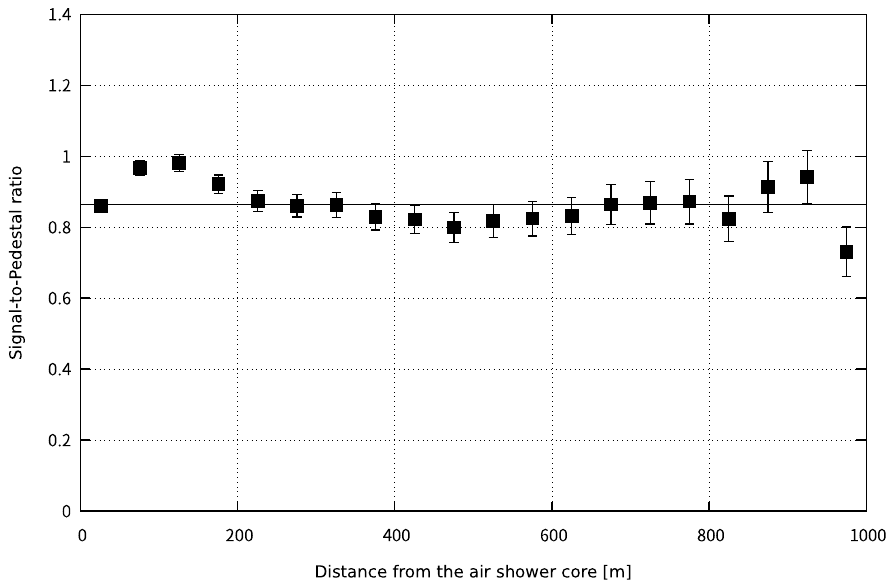}
    \vspace{-5cm}
     \subcaption{Lateral variations in the signal-to-pedestal ratio of air showers generated under conditions assuming the cosmic ray composition listed in the Table~\ref{tb:SIM_setting_train1}.}
     \label{fig:Lateral_Rsp_Norikura_B}
   \end{center}
 \end{minipage}
       \vspace{0cm}
   \caption{
      Lateral variation in the signal-to-pedestal ratio of 511\,keV gamma rays as a function of distance from the air shower core.
    The horizontal axis shows the distance from the air shower core and the vertical axis shows the $R_\mathbf{SP}$ values of 511\,keV gamma-rays.
    The solid line shows the average of all data points.
 }
 \label{fig:Lateral_Rsp_Norikura}
 \end{figure}
%
%%% Fig.6 %%%%%%%%%%%%%%%%%%%%%%%%%%%%
%
\begin{figure}[htbp]
 \begin{minipage}{0.5\hsize}
  \vspace{3cm}
   \begin{center}
    \includegraphics[width=5.cm,angle=0, bb=0 0 300 200]{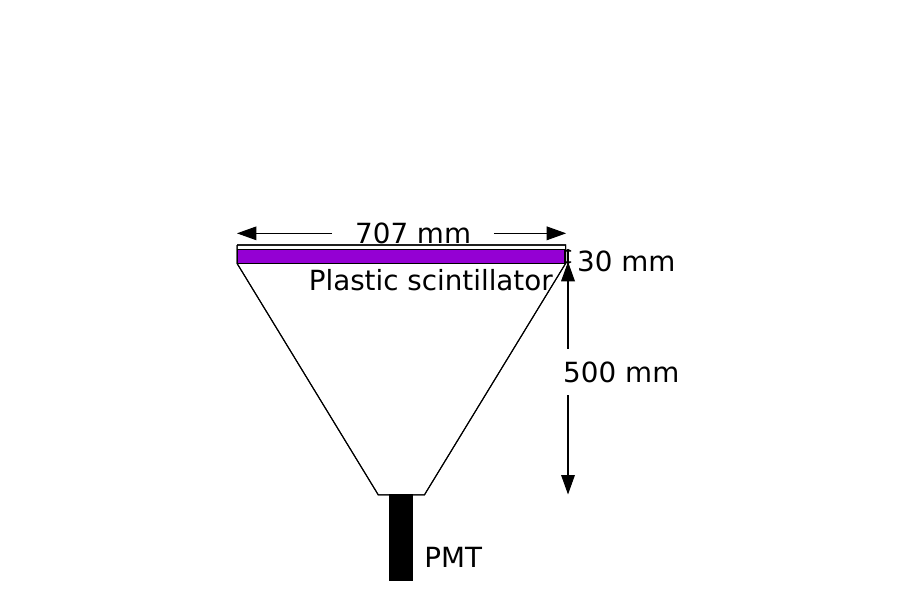}
     \subcaption{AS detector}
     \label{fig:NU_AS_detector}
   \end{center}
 \end{minipage}
  \begin{minipage}{0.5\hsize}
   \vspace{3cm}
    \begin{center}
     \includegraphics[width=5.cm,angle=0, bb=0 0 300 200]{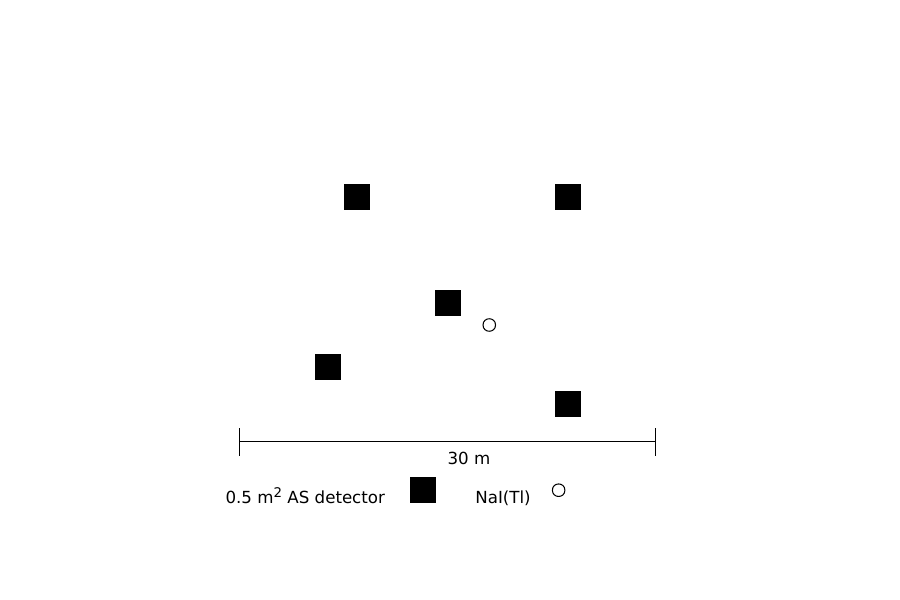}
      \subcaption{Air shower detector array}
      \label{fig:NU_AS_fig}
   \end{center}
  \end{minipage}
  \caption{
Figure (a) shows structure of an AS detector of a plastic scintillator of an area of 0.5\,m$^2$ and a thickness of 3\,cm, and a photomultiplier tube.
 Figure (b) is top view of the air shower array and NaI(Tl) crystal scintillator installed at Nihon University.
 The black squares show scintillation detectors comprising the air shower array. 
 The black circle shows a gamma-ray detector.
  }
 \label{fig:NU_experiment}
 \end{figure}
%
%%% Fig.7 %%%%%%%%%%%%%%%%%%%%%%%%%%%%
%
\begin{figure}[!hbt]
\includegraphics[width=8cm,angle=0]{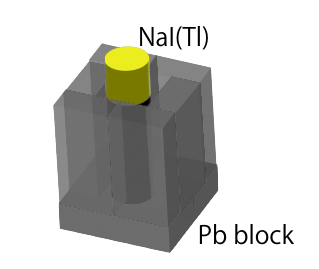}\par
\vspace{2cm}
\caption{
The detector consists of a NaI(Tl) crystal scintillator with a size of 7.6-cm-diameter $\times$ 7.6-cm-long, and a photomultiplier tube surrounded by 5\,cm thick lead shielding.}
\par
\label{fig:NU_NaI}
\end{figure}
%
%%% Fig.8 %%%%%%%%%%%%%%%%%%%%%%%%%%%%
%
\begin{figure}[htbp]
 \begin{minipage}{1.0\hsize}
  \vspace{0cm}
   \begin{center}
    \includegraphics[width=7.cm,angle=0, bb=0 0 300 200]{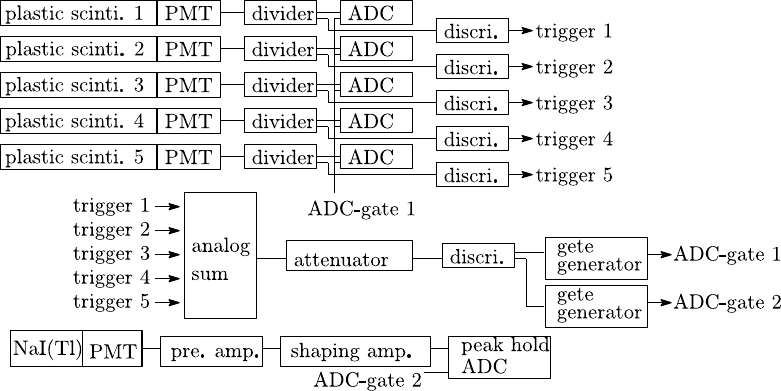}
     \subcaption{DAQ for the any-2 trigger.}
     \label{fig:DAQ_NU_a}
   \end{center}
 \end{minipage}
  \begin{minipage}{1.0\hsize}
   \vspace{0cm}
    \begin{center}
     \includegraphics[width=7.cm,angle=0, bb=0 0 300 200]{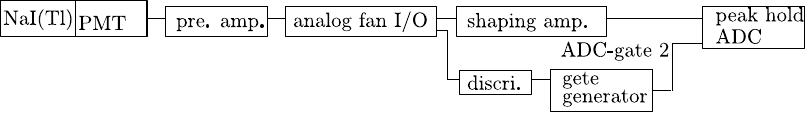}
      \subcaption{DAQ for self-trigger.}
      \label{fig:DAQ_NU_b}
   \end{center}
  \end{minipage}
  \caption{
  Block diagram of the data acquisition system for AS detectors and NaI(Tl) detectors.
  }
 \label{fig:DAQ_NU}
 \end{figure}
%
%%% Fig.9 %%%%%%%%%%%%%%%%%%%%%%%%%%%%
%
\begin{figure}[!hbt]
 \begin{minipage}{0.5\hsize}
   \begin{center}
   \vspace{-3cm}
     \includegraphics[width=7cm,angle=0]{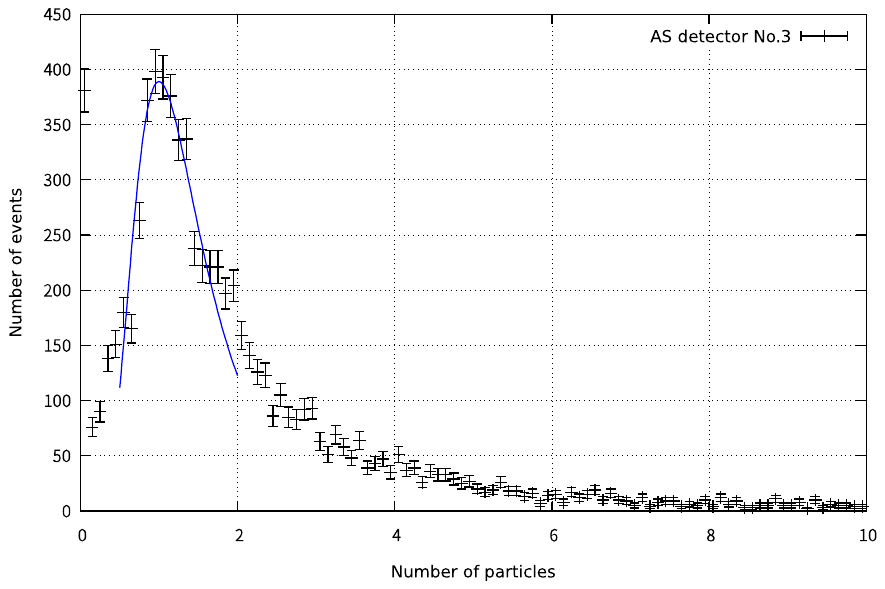}
   \vspace{-3cm}
     \subcaption{Number of particles measured by an AS detector synchronized with the any-2 trigger.}
     \label{fig:NU_AS_CHAR_SINGLE}
   \end{center}
 \end{minipage}
\begin{minipage}{0.5\hsize}
  \vspace{-3cm}
   \begin{center}
    \vspace{-1cm}
    \includegraphics[width=10cm,angle=0]{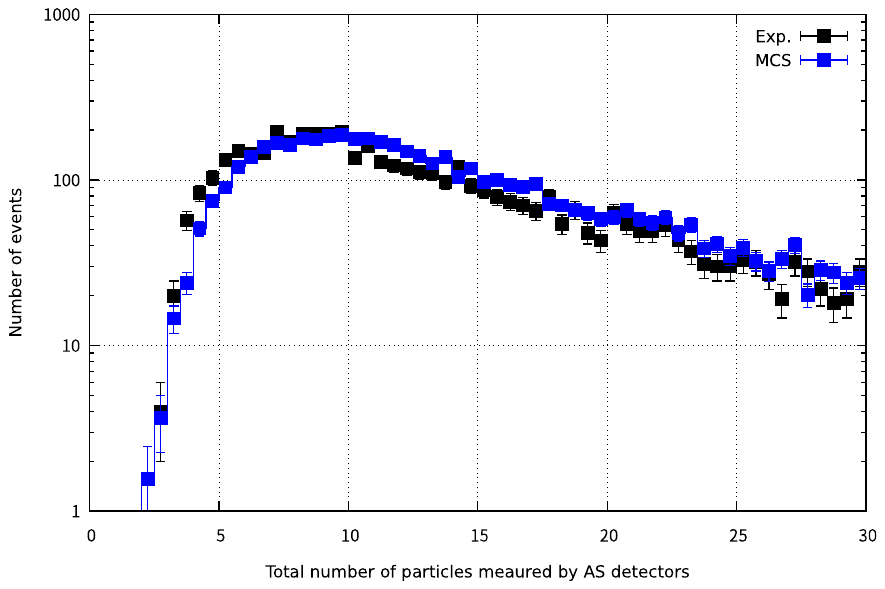}\par
     \vspace{-1cm}
     \subcaption{Total number of particles measured by AS array synchronized with any-4-trigger.}
     \label{fig:NU_AS_CHAR_SumP}
   \end{center}
 \end{minipage}
\vspace{-2cm}
\begin{minipage}{0.6\hsize}
  \vspace{-2cm}
   \begin{center}
    \vspace{0cm}
    \includegraphics[width=10cm,angle=0]{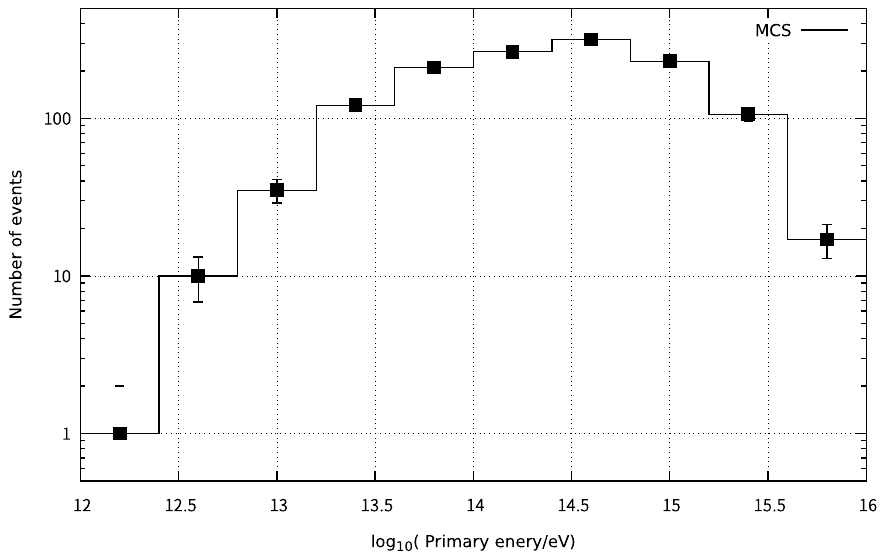}\par
     \vspace{-4cm}
     \subcaption{Primary energy of events generated by MC simulation.}
     \label{fig:NU_AS_CHAR_PrmE}
   \end{center}
 \end{minipage}
\vspace{2cm}
\caption{
Number of particles and the primary energy measured by the AS detector.
Figure (a) shows particle number distribution of an AS detector synchronized with the any-4 trigger.
The solid black line shows experimental results, while the blue line shows the Landau fitting function with the peak value of 1. 
Figure (b) shows total number of particles measured by the AS detector array with the any-4 trigger.
The solid black line shows experimental results, while the blue line shows Monte Carlo simulation(MCS) results.
The Figure (c) shows the primary energy for Monte Carlo events between 7 and 9 in Figure (b).
}
\par
\label{fig:NU_AS_CHAR}
\end{figure}
%
%%% Fig.10 %%%%%%%%%%%%%%%%%%%%%%%%%%%%
%
\begin{figure}[!hbt]
 \begin{minipage}{1.0\hsize}
  \vspace{0cm}
   \begin{center}
       \vspace{-5cm}
     \includegraphics[width=10cm,angle=0]{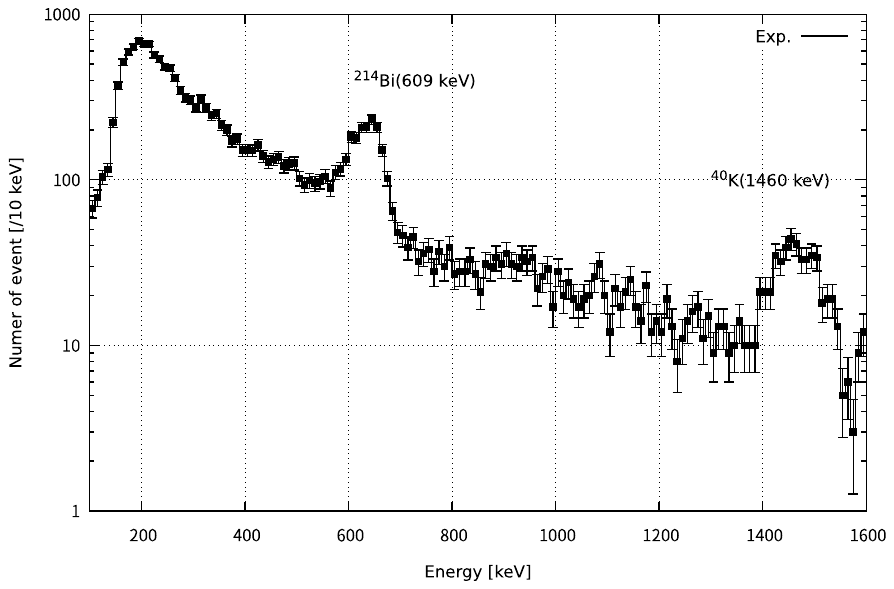}\par
       \vspace{-4cm}
     \subcaption{Energy spectrum of NaI(Tl) detector measured with a self-trigger.}
     \label{fig:NU_NaI_spectra_a}
   \end{center}
 \end{minipage}
\begin{minipage}{0.5\hsize}
   \begin{center}
          \vspace{-4cm}
    \includegraphics[width=9cm,angle=0]{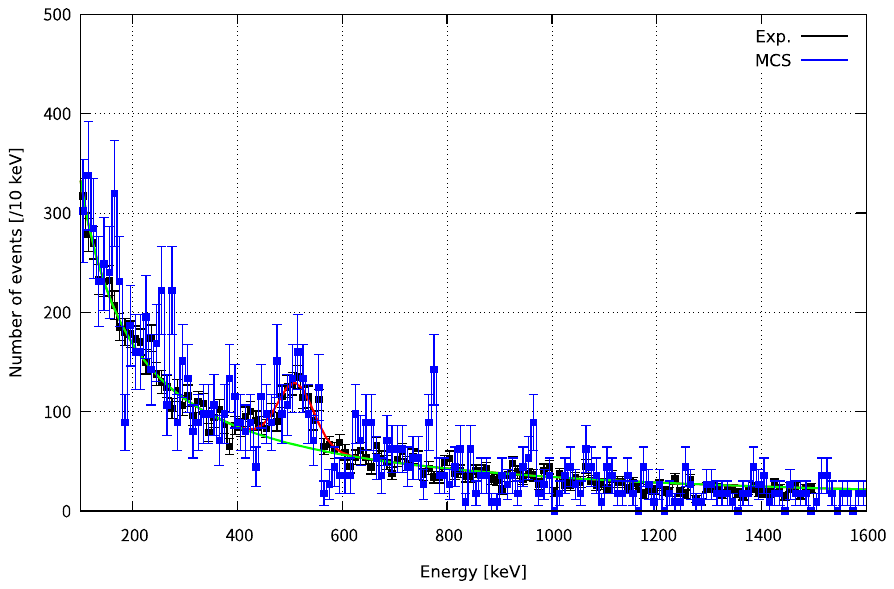}\par
  \vspace{-4cm}
     \subcaption{Experimental (black) and simulated (blue) NaI(Tl) energy spectra measured with the any-4-trigger.
       }
     \label{fig:NU_NaI_spectra_b}
   \end{center}
 \end{minipage}
\vspace{0cm}
\begin{minipage}{0.5\hsize}
   \begin{center}
          \vspace{-4cm}
    \includegraphics[width=9cm,angle=0]{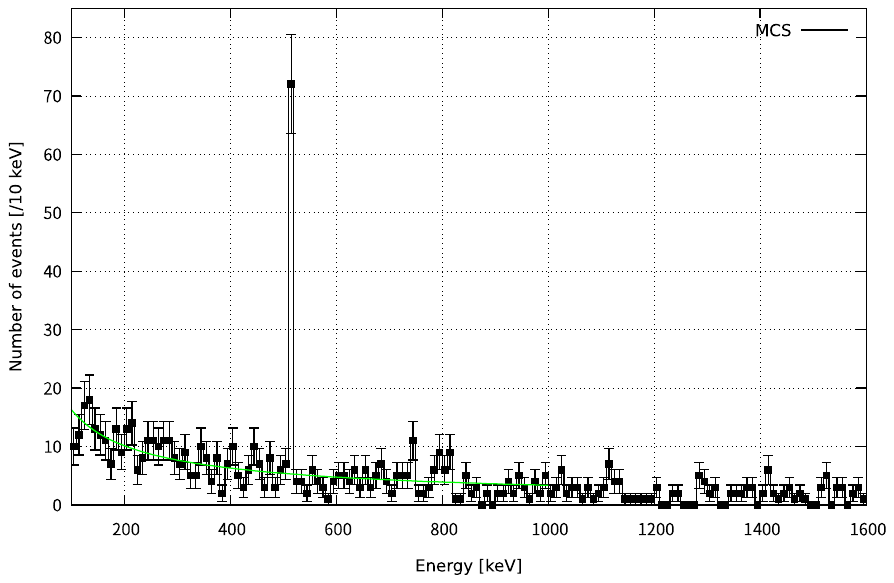}\par
  \vspace{-4cm}
     \subcaption{MC's result of the NaI(Tl) energy spectrum measured using the any-4-trigger. \textcolor{red}{This is the result from the raw MCS data.
      }}
     \label{fig:NU_NaI_spectra_c}
   \end{center}
 \end{minipage}
\vspace{0cm}
\caption{
Energy spectrum of NaI(Tl) detector.
Figure (a) shows the experimental result using the data acquisition system in Figure~\ref{fig:DAQ_NU}(b).
Figure (b) shows the results  synchronized with the any-4-trigger of the air shower detectors.
\textcolor{red}{
The black histogram shows the experimental result. 
The blue histogram shows the MCS results; it is a distribution that incorporates detector fluctuations and background noise into the results shown in Figure (c).
The green curve shows the curve fitted to the experiment using equation~\ref{eq:pedfunc}.
The red curve is a fitted curve obtained by adding a Gaussian function to the green curve.
Figure (c) shows the MCS result using the raw data.
The green curve shows the curve fitted using equation~\ref{eq:pedfunc}.
}
}
\par
\label{fig:NU_NaI_spectra}
\end{figure}
%
%
%%% Fig.11 %%%%%%%%%%%%%%%%%%%%%%%%%%%%
%
\begin{figure}[!hbt]
\includegraphics[width=15cm,angle=0]{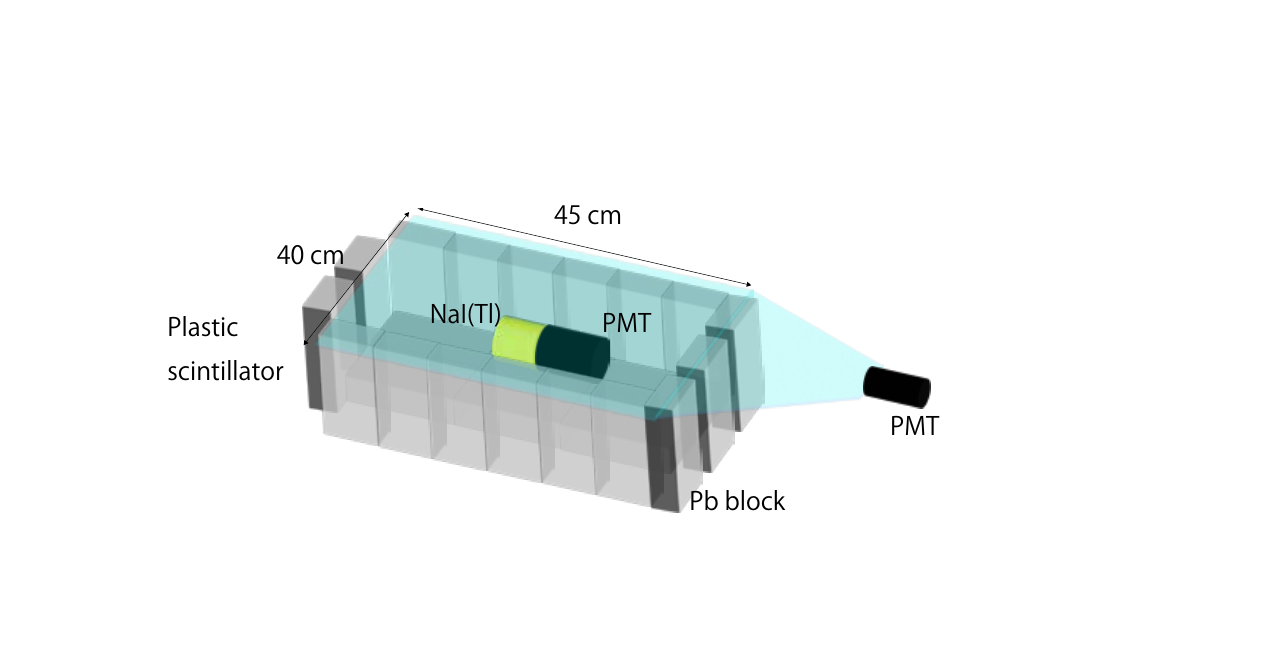}\par
\vspace{2cm}
\caption{
Structure of the gamma-ray detector installed at the Norikura observatory of the Institute for Cosmic Ray Research, University of Tokyo.
The detector consists of a NaI(Tl) crystal scintillator with a size of 7.6-cm-diameter $\times$ 7.6-cm-long, and a photomultiplier tube surrounded by 5 cm thick lead shielding.
A plastic scintillator measuring 40\,cm $\times$ 45\,cm $\times$ 0.5\,cm was placed above the detector.
}
\par
\label{fig:Norikura_NaI}
\end{figure}
%
%%% Fig.12 %%%%%%%%%%%%%%%%%%%%%%%%%%%%
%
\begin{figure}[!hbt]
 \begin{minipage}{1.0\hsize}
  \vspace{0cm}
   \begin{center}
       \vspace{-1cm}
    \includegraphics[width=9cm,angle=0]{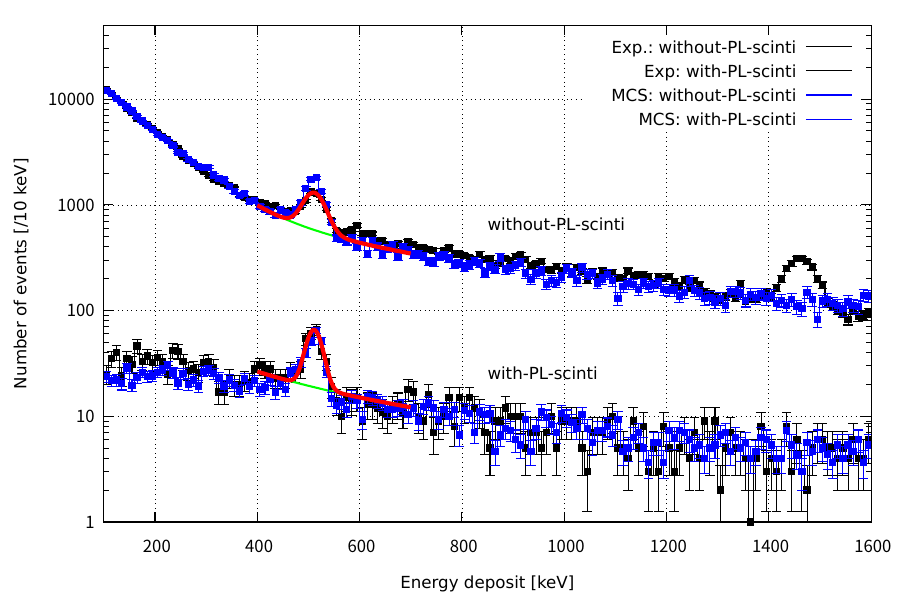}\par
       \vspace{0cm}
     \subcaption{Energy spectrum of NaI(Tl) detector measured in the experiment.
     }
     \label{fig:Norikura_Exp_NaI}
   \end{center}
 \end{minipage}
 \begin{minipage}{1.0\hsize}
  \vspace{-1cm}
   \begin{center}
       \vspace{-3cm}
    \includegraphics[width=10cm,angle=0]{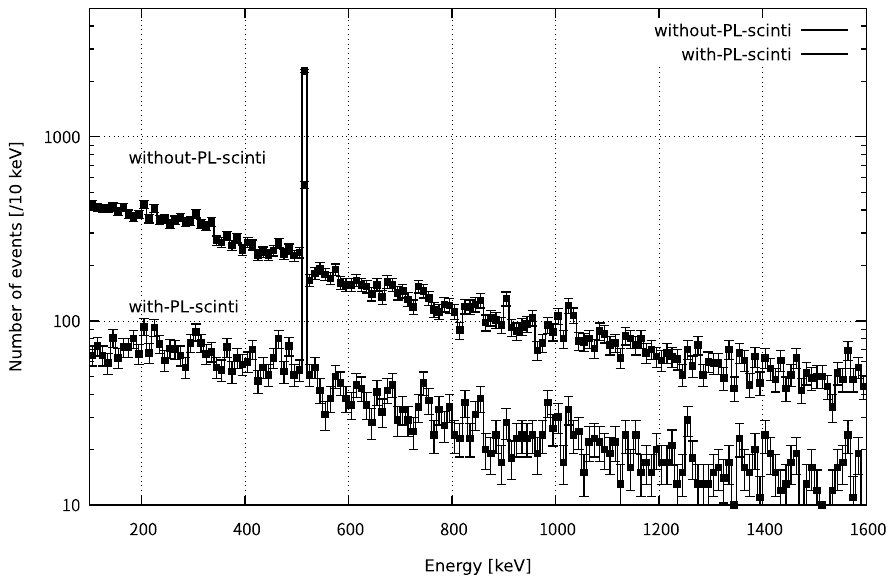}\par
       \vspace{-4cm}
     \subcaption{Energy spectrum with the raw MC events. }
     \label{fig:Norikura_Sim_NaI}
   \end{center}
 \end{minipage}
 \vspace{0cm}
\caption{
\textcolor{red}{
Energy spectrum of NaI(Tl) detector.
The black histograms in Figure (a) show the experimental results, and the blue histograms show Monte Carlo results.
The upper two histograms show data acquired via self-trigger ("The without-PL-scinti mode"), and the lower two histograms show events coinciding with the upper plastic scintillation detector ("The with-PL-scinti mode").
The MC spectra in Figure (a) were scaled by factors of 0.42 (without-PL-scinti) and 3 (with-PL-scinti) for comparison.
In Figure (a), the green curve is fitted to the experimental data, which are based on the sum of functions with equation~\ref{eq:pedfunc} and an exponential function.
The red curve is a fitted curve obtained by adding a Gaussian function with a mean of 511\,keV to the green curve.
Figure (b) shows the result using raw MC data.
}
}
\par
\label{fig:Norikura_NaI_ESpec}
\end{figure}
%
%%% Fig.13 %%%%%%%%%%%%%%%%%%%%%%%%%%%%
%
\begin{figure}[!hbt]
\vspace{-5cm}
\includegraphics[width=15cm,angle=0]{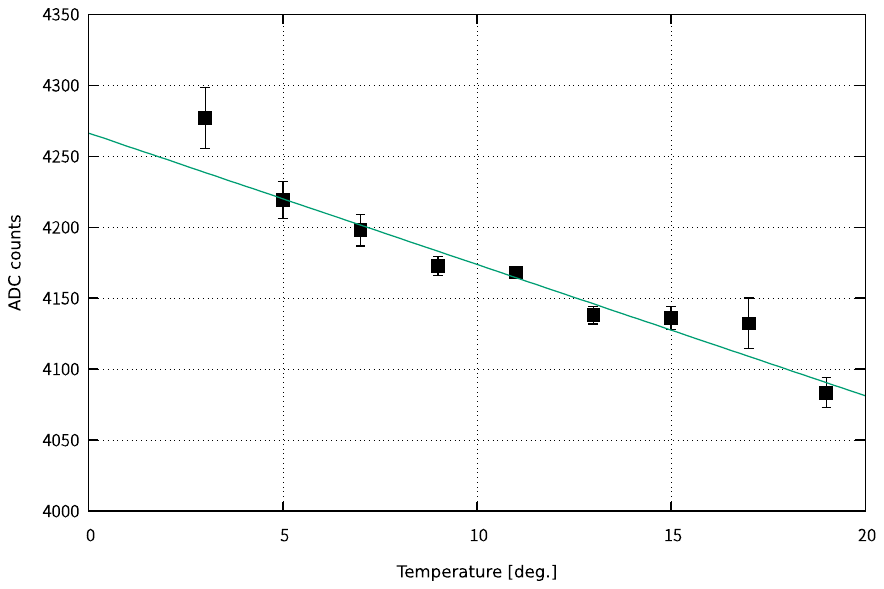}\par
\vspace{0cm}
\caption{
Temperature dependence of the NaI(Tl) detector.
The vertical axis shows ADC channel of the 511 keV peak, the horizontal axis shows ambient temperature.
%, and the color scale indicates event frequency.
Temperature is divided into 2-degree bins, and the average values are shown as black plots.
The solid line shows the linear fit.
}
\par
\label{fig:Norikura_T_avADC}
\end{figure}